\documentclass[aps,prd,reprint,longbibliography,superscriptaddress,nofootinbib]{revtex4-2}

\usepackage[whole]{bxcjkjatype}

\usepackage{graphicx}
\usepackage{here}

\usepackage{amsmath,amssymb}
\usepackage{bm}
\usepackage{mathrsfs}
\usepackage{braket}
\usepackage{cancel}
\usepackage{siunitx}

\usepackage{comment}
\usepackage{xcolor}
\usepackage[normalem]{ulem}

\usepackage{subfiles}

\usepackage{hyperref}

\usepackage[percent]{overpic}
\usepackage{booktabs}
\usepackage{tabularx}

\begin{document}

\title{Probing the Quantum Nature of Inflation with a Superconducting-Circuit Analogue
}

\author{Haruna~Katayama}
\email{halna496@hiroshima-u.ac.jp}
\affiliation{Graduate School of Integrated Arts and Sciences, Hiroshima University, Higashihiroshima 739-8521, Japan}
\affiliation{Department of Physics and Astronomy, Dartmouth College, Hanover, New Hampshire 03755, USA}
\author{Tomohiro~Fujita}
\affiliation{Department of Physics, Ochanomizu University, Bunkyo, Tokyo 112-8610, Japan}
\affiliation{Kavli Institute for the Physics and Mathematics of the Universe (WPI),
The University of Tokyo Institutes for Advanced Study,
The University of Tokyo, Chiba 277-8583, Japan}

\begin{abstract}
In standard cosmology, the large-scale structure of the Universe originates from quantum fluctuations during inflation, yet this quantum origin remains unverified by observations. Here, we propose a superconducting-circuit analogue of inflation that brings its quantum dynamics into a controllable laboratory setting. By modulating the magnetic flux applied to a ring-shaped dc-SQUID array, we show how the Mukhanov–Sasaki dynamics of (3+1)-dimensional inflation can be reproduced in a one-dimensional circuit, including the amplification and squeezing of vacuum fluctuations. As a concrete first target, we derive a quantum consistency relation connecting the cosmologically observable power spectrum to the underlying quantum entanglement. We then show that two-port microwave quadrature measurements can access both quantities, enabling a laboratory test of this prediction. Our proposal opens a new avenue for exploring the quantum properties of inflation that are difficult to access directly through observations of the Universe.
\end{abstract}

\maketitle

\section{Introduction}
Inflation is a leading framework for describing the physics of the early Universe and is now widely accepted as part of the standard cosmological paradigm~\cite{Mukhanov2005,Weinberg2008,Baumann2009}. A central prediction of inflation is that microscopic quantum fluctuations are stretched to cosmological scales by the accelerated, nearly exponential expansion of the Universe and subsequently evolve into the large-scale structure of the Universe observed today. This process is expected to produce a nearly scale-invariant power spectrum, along with quantum entanglement between modes with opposite wavevectors $\bm k$ and $-\bm k$. Indeed, cosmological observations, particularly measurements of the temperature and polarization anisotropies in the cosmic microwave background (CMB) and the large-scale distribution of galaxies, are consistent with the nearly scale-invariant primordial power spectrum predicted by inflation~\cite{PlanckInflation2020,DESIFullShape2025}.
However, whether the fluctuations that seeded cosmic structure truly had a quantum origin remains observationally unverified. Cosmological observations primarily probe the statistical properties of the fluctuations rather than their quantum nature. In particular, it has been pointed out that the observed two-point correlations alone can also be reproduced by a classical stochastic field with the same statistics \cite{Martin2016}. Thus, directly testing the quantum origin of present-day cosmic structure, a central prediction of standard inflationary cosmology, remains a major challenge.

Analogue gravity has emerged as a promising approach for investigating quantum phenomena that are otherwise difficult to probe directly, using controllable laboratory systems to mimic the behavior of fields in curved spacetime ~\cite{Barcelo2026}. It originated with Unruh's proposal that acoustic horizons in fluids could generate thermal phonon radiation analogous to Hawking radiation~\cite{Hawking1975,Unruh1981}. Since then, analogue black holes have been proposed in a wide range of laboratory systems by creating effective horizons through spatial control of the flow velocity of a medium or the propagation speed of excitations~\cite{Garay2000,Leonhardt1999,Philbin2008,Gerace2012,Horstmann2010,Schutzhold2005,Nation2009,Katayama2020PRD,Katayama2021IEEE,Katayama2021PRD,Katayama2021SR,Katayama2021Universe,Katayama2023,Yamauchi2026}. Indeed, experiments have reported Hawking-like mode conversion~\cite{Rousseaux2008,Weinfurtner2011,Euve2016,Drori2019} and quantum correlations between Hawking radiation and its partner modes~\cite{Steinhauer2016}.

This framework has also been extended to analogue cosmology, which aims to simulate cosmological spacetimes and associated field dynamics in controllable laboratory systems. In particular, cosmic expansion described by the Friedmann--Lemaître--Robertson--Walker (FLRW) spacetimes can be simulated by temporally modulating laboratory system parameters. The effective FLRW spacetimes have been proposed in Bose--Einstein condensates through the condensate expansion~\cite{Uhlmann2005,Cha2017,Prain2010} or temporal modulation of interatomic interactions~\cite{Fischer2004}.
Indeed, cosmological particle creation has been experimentally observed in analogues of (2+1)-dimensional FLRW expansion using the latter approach~\cite{Viermann2022,Sparn2024}, and theoretical studies have also advanced toward the experimental detection and quantification of entanglement between particle pairs generated by expansion~\cite{Bhardwaj2024,Agullo2024}. 
In addition, cosmological particle production has also been observed in a quantum fluid of light simulating a sudden expansion of a (3+1)-dimensional FLRW spacetime~\cite{Steinhauer2022N}, while phonon-pair production and entanglement between the motional states of ions have been demonstrated in trapped-ion systems simulating a Klein--Gordon field in an expanding (1+1)-dimensional FLRW spacetime~\cite{Fey2018,Wittemer2019}.

To further advance analogue cosmology and establish a closer connection with standard cosmology, it is essential to move beyond demonstrating generic quantum-field effects in idealized expanding spacetimes toward reproducing processes believed to have occurred in the actual Universe. Recent analogue experiments on preheating represent an important step in this direction~\cite{Eckel2018,Gondret2025}. Inflation is a particularly compelling target, as it is believed to have amplified quantum vacuum fluctuations into the seeds of the cosmic structures  observed today. In particular, a (3+1)-dimensional quasi-de Sitter spacetime, corresponding to a nearly exponentially expanding FLRW spacetime, provides a natural starting point for investigating the quantum dynamics of standard slow-roll inflation. 
Nevertheless, previous analogue experiments on cosmological expansion have primarily been limited to lower-dimensional spacetimes or non-de Sitter expansion histories, and thus experimentally testing the quantum predictions of (3+1)-dimensional inflation remains an outstanding challenge. 
Achieving these goals requires a single platform capable of reproducing the relevant (3+1)-dimensional mode dynamics, realizing sufficiently large inflationary
amplification of quantum fluctuations, and precisely measuring the resulting quantum correlations.

To address these challenges, superconducting quantum circuits offer several advantages, including low thermal noise and rapid and precise control over circuit parameters. Indeed, the generation of microwave photons from the vacuum and two-mode squeezing have been experimentally demonstrated through the dynamical Casimir effect induced by rapid modulation of the magnetic flux threading dc superconducting quantum interference devices (dc-SQUIDs)~\cite{Wilson2011,Lahteenmaki2013}. Furthermore, quantum entanglement in microwave fields has been experimentally quantified using covariance matrices reconstructed from in-phase and quadrature (IQ) measurements~\cite{Eichler2011,Schneider2020,Esposito2022,Perelshtein2022}. These capabilities make superconducting quantum circuits a promising platform for analogue inflation. While Tian et al. proposed a dc-SQUID array to simulate cosmological particle creation in an asymptotically static (1+1)-dimensional FLRW spacetime~\cite{Tian2017}, its extension to (3+1)-dimensional inflation remains unexplored.

In this paper, we propose a scheme using an array of dc-SQUIDs controlled by a time-dependent external magnetic flux to simulate the mode dynamics of (3+1)-dimensional inflation. We also derive a quantum consistency relation (QCR) for inflationary quantum fluctuations and propose a method for its experimental verification. 
Rather than constructing the corresponding (3+1)-dimensional FLRW metric, our approach directly implements the 
Mukhanov–Sasaki equation, which governs the evolution of the quantum fluctuations during inflation.
In this equation, the effects of cosmic expansion appear as a time-dependent effective potential, which can be engineered by tuning the Josephson energy of the SQUIDs via an external magnetic flux. In the de Sitter limit, this potential takes a simple inverse-square form in an appropriate time coordinate, potentially enabling the simulation of quantum dynamics associated with a larger amount of cosmic expansion than is accessible through direct implementations of effective spacetime metrics.

During inflation, quantum vacuum fluctuations are amplified through two-mode squeezing, giving rise to both the power spectrum and entanglement between modes with opposite wavevectors. We derive a QCR linking them, which holds for a broad class of inflationary models. We also propose a readout protocol in which inflationary dynamics are generated in a ring-shaped dc-SQUID array, and the resulting excitations are released into two external transmission lines coupled to the ring after the modulation ends. IQ measurements of the output microwave field allow the reconstruction of the covariance matrix, from which the field spectrum and quantum entanglement can be extracted, enabling an experimental test of the QCR. Furthermore, by quantitatively assessing the experimental feasibility of the proposed scheme, we demonstrate that the QCR can be experimentally tested in our system. This provides an opportunity to explore the connection between a cosmologically observable quantity and an intrinsically quantum property of inflationary fluctuations
in a controllable quantum system.

\section{Inflationary fluctuations and a quantum consistency relation}
\label{sec:infinite-space-reference}
We first review the standard theory of linear quantum fluctuations in an infinite spatial domain during quasi-de Sitter inflation, allowing for small deviations from the exponential expansion of de Sitter spacetime to account for the observed spectral tilt. We focus on the primordial power spectrum and quantum entanglement between modes with opposite wavevectors and derive a QCR relating these two quantities.  For comprehensive treatments of inflationary perturbation theory,
see standard textbooks~\cite{Mukhanov2005,Weinberg2008,Baumann2009}.

\subsection{Inflationary fluctuations and the power spectrum}
To describe an inflationary universe, we consider a spatially flat (3+1)-dimensional FLRW spacetime with the line element
\begin{align}
\mathrm{d}s^2=a^2(\tau)\left(-\mathrm{d}\tau^2+\mathrm{d}\bm{x}^2\right),
\label{eq:FLRW}
\end{align}
where $\tau$ is the conformal time, related to the
cosmic time $t$ by $\mathrm{d}\tau = \mathrm{d}t/a(t)$, $\bm{x}$ denotes the
comoving spatial coordinates, and $a(\tau)$ is the scale factor
describing cosmic expansion. Note that $\tau$ increases from $-\infty$ to $0^-$ as cosmic time progresses. In this section, we use natural units ($c=\hbar=1$).

The dynamics of scalar perturbations during inflation are described by the Mukhanov--Sasaki variable $\hat v(\tau,\bm x)$. For a broad class of inflationary models, including standard single-field inflation, its Fourier modes approximately satisfy the Mukhanov--Sasaki equation in the form~\cite{Sasaki1986,Mukhanov1988,Baumann2022}
\begin{align}
\frac{{\rm d}^2\hat v_{\bm{k}}}{{\rm d}\tau^2}
+
\left(
k^2-\frac{2+\gamma}{\tau^2}
\right)
\hat v_{\bm{k}}
=0,
\qquad
k=|\bm{k}|,
\label{eq:MS}
\end{align}
where $\gamma$ is a parameter that depends on the details of the inflationary model. As we will see below, cosmological observations indicate that $|\gamma|\ll 1$, with $\gamma=0$ corresponding to exact de Sitter expansion.  This equation is the target of our analogue inflation, as it captures the essential dynamics of quantum fluctuations during inflation.  Importantly, the effects of cosmic expansion are encoded in a time-dependent effective mass squared, $m_{\mathrm{eff}}^2(\tau)=-(2+\gamma)/\tau^2$, in the corresponding Klein--Gordon equation. 
This property allows us to reproduce the mode dynamics of inflation without constructing the corresponding curved spacetime geometry.

Equation~\eqref{eq:MS} shows that each Fourier mode behaves as a quantum harmonic oscillator with a time-dependent effective frequency $\omega_k(\tau)$, given by
\begin{align}
\omega_k^2(\tau)
&=
k^2-\frac{2+\gamma}{\tau^2}
\notag\\
&\simeq
\begin{cases}
k^2,
& (z\gg 1;\
\text{early times}) 
\\[0.4em]
-\dfrac{2+\gamma}{\tau^2},
& (z\ll1;\ 
\text{late times})
\end{cases},
\label{eq:effective-frequency}
\end{align}
where we have introduced the dimensionless variable $z\equiv-k\tau$, which decreases as time progresses for each mode. At early times ($z\gg1$), $\omega_k^2\simeq k^2>0$, and each mode undergoes stable oscillations as an ordinary harmonic oscillator. As time progresses ($\tau\xrightarrow{}0^-$), the second term, representing the time-dependent effective mass squared, becomes increasingly dominant. At late times ($z\ll1$), the effective squared frequency becomes negative, $\omega_k^2<0$, and each mode behaves as an inverted harmonic oscillator, leading to the amplification of quantum fluctuations. Thus, the evolution of quantum fluctuations during inflation can be understood as a transition from an oscillatory regime to an amplification regime, driven by the time-dependent effective mass squared.

To explicitly describe the quantum evolution, we expand
each Fourier mode of the Mukhanov--Sasaki variable as
\begin{align}
\hat v_{\bm k}(\tau)
=
v_k(\tau)\hat a_{\bm k}
+
v_k^*(\tau)\hat a^\dagger_{-\bm k},
\end{align}
where $v_k(\tau)$ is the mode function, and
$\hat a_{\bm k}$ and $\hat a^\dagger_{\bm k}$
are the annihilation and creation operators
associated with the initial vacuum state, respectively.
Imposing the initial condition
$v_k(\tau)\simeq e^{-ik\tau}/\sqrt{2k}$ at $z\gg1$,
corresponding to the Bunch--Davies vacuum~\cite{BunchDavies1978}, and assuming a constant $\gamma$, the mode equation can be solved analytically as
\begin{align}
\begin{aligned}
v_k(\tau)
&=
\frac{\sqrt{-\pi\tau}}{2}
e^{i\pi(2\nu+1)/4}
H_\nu^{(1)}(-k\tau)
\label{eq:MS-solution}
\\
&\xrightarrow{z\ll 1}
-i\,e^{i\pi(2\nu+1)/4}
\frac{2^{\nu-1}\Gamma(\nu)}{\sqrt{\pi}}\,
k^{-\nu}(-\tau)^{\frac12-\nu},
\end{aligned}
\end{align}
where $\nu\equiv\sqrt{9/4+\gamma}$ and
$H_\nu^{(1)}$ denotes the Hankel function
of the first kind.
The second line gives the late-time asymptotic form.

To characterize the fluctuations generated during inflation, we define the power spectrum $\mathcal{P}_v(k,\tau)$ of the Mukhanov--Sasaki variable through the two-point correlation function, taking the expectation value
in the initial Bunch--Davies vacuum state,
\begin{align}
\left\langle
\hat v_{\bm k}(\tau)\hat v_{\bm k'}(\tau)
\right\rangle
=
(2\pi)^3\delta^{(3)}(\bm k+\bm k')
\frac{2\pi^2}{k^3}\mathcal{P}_v(k,\tau).
\end{align}
Using the mode expansion, we obtain
\begin{align}
\begin{aligned}
\mathcal{P}_v(k,\tau)
&=\frac{k^3}{2\pi^2}|v_k(\tau)|^2\\
&\xrightarrow{z\ll1}
\frac{2^{2\nu-3}\Gamma^2(\nu)}{\pi^3}
k^{3-2\nu}(-\tau)^{1-2\nu}.
\end{aligned}
\label{eq:Pv-def}
\end{align}
Thus, while the amplitude of each mode grows with time in the late-time regime, the wavenumber dependence of the power spectrum is determined only by $\nu$. Cosmological observations probe the curvature perturbation, which is related to the Mukhanov--Sasaki variable by a time-dependent but $k$-independent factor.
Therefore, their power spectra have the same wavenumber dependence, which is conventionally
characterized by the scalar spectral index,
\begin{align}
n_s-1
&\equiv
\left.\frac{\partial\ln\mathcal P_v(k,\tau)}{\partial\ln k}\right|_\tau\\
&=3+
2z\operatorname{Re}
\left[
\frac{H_\nu^{(1)\prime}(z)}
{H_\nu^{(1)}(z)}
\right]
\\
&\xrightarrow{z\ll 1}
3-2\nu,
\label{eq:ns-main}
\end{align}
where the prime denotes differentiation with respect to $z$.
Here, $n_s=1$ corresponds to a scale-invariant spectrum, independent of wavenumber. The scalar spectral index has been measured with high precision through CMB observations, yielding~\cite{Louis2025}
\begin{align}
n_s=0.9709\pm0.0038
\qquad (68\%~{\rm CL}).
\label{eq:ns value}
\end{align}
This observed value corresponds to $\gamma\simeq0.044$, indicating that the primordial spectrum is close to the scale-invariant de Sitter limit ($\gamma=0$), while small deviations from this limit can be precisely measured through cosmological observations.

\subsection{Two-mode squeezing and quantum entanglement generated during inflation}
\label{Two-mode squeezing and quantum entanglement generated during inflation}
Beyond the amplification captured by the power spectrum, the quantum evolution of the Mukhanov--Sasaki modes during inflation generates two-mode squeezing between the $\bm{k}$ and $-\bm{k}$ modes.

For simplicity, we assume that the time-dependent effective mass squared vanishes abruptly at a finite time $\tau_f$, after which the modes evolve freely with frequency $\omega_k=k$. The annihilation operators $\hat a_{\bm{k}}$ associated with the initial vacuum and $\hat c_{\bm{k}}$ associated with the final free modes are related by the Bogoliubov transformation
\begin{align}
\hat c_{\bm{k}}
&=
\alpha_k \hat a_{\bm{k}}
+
\beta_k^* \hat a^\dagger_{-\bm{k}},
\\
\hat c_{-\bm{k}}
&=
\alpha_k \hat a_{-\bm{k}}
+
\beta_k^* \hat a^\dagger_{\bm{k}},
\end{align}
where the Bogoliubov coefficients are expressed in terms of the mode function $v_k$ and its time derivative as
\begin{align}
\alpha_k
&=
\sqrt{\frac{k}{2}}\,v_k(\tau_f)
+
\frac{i}{\sqrt{2k}}\,\left.\frac{{\rm d}v_k}{{\rm d}\tau}\right|_{\tau=\tau_f},
\\
\beta_k
&=
\sqrt{\frac{k}{2}}\,v_k(\tau_f)
-
\frac{i}{\sqrt{2k}}\,\left.\frac{{\rm d}v_k}{{\rm d}\tau}\right|_{\tau=\tau_f}.
\label{eq:alpha-beta-main}
\end{align}
The canonical commutation relations require $|\alpha_k|^2-|\beta_k|^2=1$.
The mean occupation number of each final free mode is defined through
\begin{align}
\left\langle
\hat c_{\bm{k}}^\dagger
\hat c_{\bm{k}'}
\right\rangle
=
(2\pi)^3\delta^{(3)}(\bm{k}-\bm{k}')N_k.
\end{align}
For the initial vacuum state, the Bogoliubov transformation yields
\begin{align}
N_k
=
|\beta_k|^2
=
\sinh^2 r_k ,
\label{eq:N-beta}
\end{align}
where $r_k$ is the squeezing parameter.

To quantify the quantum entanglement between the $\bm{k}$ and $-\bm{k}$ modes, we employ the logarithmic negativity~\cite{Vidal2002}.
In an ideal infinite homogeneous system, each $(\bm{k},-\bm{k})$ pair evolves independently
of the other pairs, forming  a pure two-mode squeezed state. For such a state, the logarithmic negativity is then given by
\begin{align}
E_N(k)
&=
2r_k
=
2\ln\left(
\sqrt{N_k+1}+\sqrt{N_k}
\right).
\label{eq:EN-r}
\end{align}
Thus, stronger mode amplification leads to greater squeezing and quantum entanglement.

We now examine the wavenumber dependence of the logarithmic negativity at $\tau=\tau_f$.
Introducing the dimensionless variable $z_f\equiv-k\tau_f$ and substituting Eq.~\eqref{eq:MS-solution} into the Bogoliubov coefficients, the mean occupation number is obtained as
\begin{align}
N_k
&=
\frac{\pi z_f}{8}
\left[
|H_\nu^{(1)}(z_f)|^2
+
\left|
H_\nu^{(1)\prime}(z_f)
+
\frac{H_\nu^{(1)}(z_f)}{2z_f}
\right|^2
\right]
-\frac12\nonumber
\\&\xrightarrow{z_f\ll 1}
\frac{2^{2\nu-3}\Gamma^2(\nu)}{\pi}
\left(\nu-\frac12\right)^2
z_f^{-(2\nu+1)}.
\end{align}
In the late-time regime, $N_k\gg1$, corresponding to strong squeezing, and Eq.~\eqref{eq:EN-r} reduces to
\begin{align}
E_N(k)
\simeq
\ln\left(4N_k\right).
\end{align}

To characterize the wavenumber dependence of the entanglement spectrum, we introduce
\begin{align}
n_E
&\equiv
\left.
\frac{\partial E_N(k)}
{\partial\ln k}
\right|_{\tau_f}\\
&=
\frac{
z_f N_k'(z_f)
}{
\sqrt{N_k(z_f)[N_k(z_f)+1]}
}
\\&\xrightarrow{z_f\ll 1}
-(2\nu+1).
\label{eq:EN-slope-qds}
\end{align}
This result shares the same physical origin as the spectral tilt of the power spectrum in Eq.~\eqref{eq:ns-main} and provides a robust prediction within the present framework.

\subsection{Quantum consistency relation}
As discussed above, the Mukhanov--Sasaki equation~\eqref{eq:MS} determines both the amplification of inflationary fluctuations and the generation of quantum entanglement between the $\bm{k}$ and $-\bm{k}$ modes. Consequently, the spectral slopes of the power spectrum
and the logarithmic negativity are not independent.
Indeed, eliminating the model-dependent parameter $\nu$
from Eqs.~\eqref{eq:ns-main} and \eqref{eq:EN-slope-qds} in the late-time regime,
we obtain the QCR,
\begin{align}
n_E \simeq n_s-5\,.
\label{eq:QCR-slope-main}
\end{align}

The significance of the QCR lies in its universality: it holds independently of the details of the inflationary model, provided that quantum fluctuations evolve
according to the Mukhanov--Sasaki equation~\eqref{eq:MS} under the assumptions
described above. Therefore, observing the QCR in primordial fluctuations would provide smoking-gun evidence for the quantum origin of cosmic structure.
Substituting the observed value in
Eq.~\eqref{eq:ns value} into
Eq.~\eqref{eq:QCR-slope-main} yields
$n_E\simeq -4.03$.
However, directly measuring the wavenumber dependence
of primordial quantum entanglement in our Universe
remains extremely challenging.

Reproducing the power spectrum alone does not establish the quantum nature of inflationary
fluctuations, while observing entanglement alone does not demonstrate its connection to the fluctuations probed by cosmological observations.
As discussed in the following sections, our analogue system allows both quantities to be measured in the same experimental platform. This allows us not only to experimentally explore the connection between cosmological observables and the underlying quantum correlations, but also to test the model-independent relation between them.

\section{Superconducting-circuit realization of inflationary dynamics}
\label{sec:model}
In this section, we show how inflationary quantum dynamics can be implemented in a dc-SQUID array. Table~\ref{tab:analog-cosmology-challenges}
summarizes the key differences between cosmic inflation and its superconducting-circuit analogue, along with our strategies for addressing these differences. We first derive the quantum field dynamics in the SQUID array and then construct a magnetic-flux modulation protocol that realizes inflationary quantum dynamics described by the Mukhanov--Sasaki equation. 

\begin{table*}[t]
  \caption{
    Key differences between cosmic inflation and its
    superconducting-circuit analogue.
    For each aspect, we compare the two systems and summarize our strategies to overcome or exploit their differences. Our approach focuses on reproducing the essential inflationary quantum dynamics rather than the entire expanding spacetime, enabling experimental tests of the QCR.
  }
  \label{tab:analog-cosmology-challenges}
  \centering
  \footnotesize
  \renewcommand{\arraystretch}{1.25}
  \setlength{\tabcolsep}{3pt}
  \begin{tabularx}{\textwidth}{
    @{}
    >{\raggedright\arraybackslash}p{0.11\textwidth}
    >{\raggedright\arraybackslash}p{0.245\textwidth}
    >{\raggedright\arraybackslash}p{0.245\textwidth}
    >{\raggedright\arraybackslash}X
    @{}
  }
    \toprule
    Aspect & Cosmic inflation & Circuit analogue & Our strategy \\
    \midrule

    \textbf{Expansion}
    &
    Quasi-exponential expansion of the FLRW metric.
    &
    Magnetic flux controls the Josephson energy $(\propto\bar t^{-2})$.
    &
    Reproduce the Mukhanov--Sasaki dynamics
    rather than the expanding geometry.
    \\
    \addlinespace[2pt]

    \textbf{Spatial}\newline\textbf{dimension}
    &
    Isotropic 3-dimensional space;\qquad
    $\mathcal P_v\propto k^3|v_k|^2$.
    &
    1-dimensional circuit;\qquad\qquad
    $\mathcal P^{\rm an}\propto k|u_k|^2$.
    &
    Exploit rotational symmetry to match
    mode dynamics in 1D and adapt the QCR.
    \\
    \addlinespace[2pt]

    \textbf{Spatial}\newline\textbf{extent}
    &
    Infinite space without boundaries.
    &
    Finite arrays have edges and discrete modes.
    &
    Use a periodic ring to remove edges
    and preserve translational symmetry
    and $\pm k$ mode pairs.
    \\
    \addlinespace[2pt]

    \textbf{Evolution}\newline\textbf{time}
    &
    Ideal evolution spans from $z\to \infty$ to $z\to0$.
    &
    Only finite-time modulation is possible.
    &
    Capture the transition from the early-time regime ($\bar z_0\gg1$) to the late-time regime ($\bar z_f\ll1$).    \\
    \addlinespace[2pt]

    \textbf{Quantum}\newline\textbf{access}
    &
    Power spectrum observable;
    entanglement difficult to probe.
    &
    Quantum states released as microwave signals.
    &
    Reconstruct the covariance matrix via 
    two-port IQ readout to extract both quantities.
    \\
    \addlinespace[2pt]

    \textbf{Mode}\newline\textbf{statistics}
    &
    Cosmic surveys probe numerous $\bm k$ modes.
    &
    Few     modes in the late-time regime;
    repeatable experiments.
    &
    Repeat for statistical precision and
    scan the end time to sample different
    $\bar z_f=-\bar k_l\bar t_f$.
    \\
    \addlinespace[2pt]

    \textbf{Inflationary}\newline\textbf{models}
    &
    Only one cosmic history.
    &
    Different dynamics programmable by magnetic flux.
    &
    Vary $\gamma$ to test the QCR
    across different inflationary models.
    \\

    \bottomrule
  \end{tabularx}
\end{table*}

\begin{figure}[t]
    \centering
    \includegraphics[width=\columnwidth]{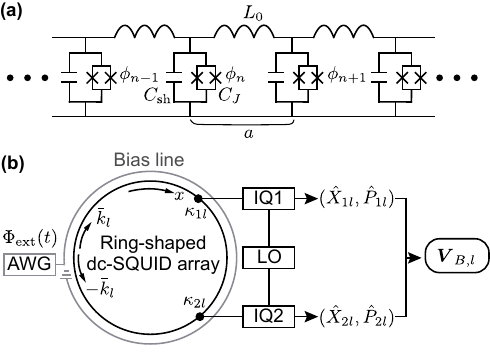}
    \caption{
    (a) Circuit model of the dc-SQUID array. The crosses represent Josephson junctions.
    Each unit cell consists of a dc-SQUID with junction
    capacitance $C_J$ and shunt capacitance $C_{\rm sh}$,
    coupled to neighboring cells through inductances $L_0$.
    The lattice spacing is $a$, and $\phi_n$ denotes
    the superconducting phase at the $n$th site.
    (b) Proposed experimental configuration using a
    ring-shaped dc-SQUID array.
    An arbitrary waveform generator (AWG) controls the time-dependent external magnetic flux through a bias line,
    implementing inflationary     dynamics.
    Two readout ports, characterized by coupling coefficients
    $\kappa_{1l}$ and $\kappa_{2l}$, are connected to
    IQ measurement chains sharing a local oscillator (LO).
    The measured quadratures are used to     construct the output covariance matrix $\bm V_{B,l}$, from which the ring-mode covariance matrix $\bm V_l(\bar t_f)$ can be reconstructed to characterize quantum correlations between modes with opposite wavenumbers.    }
    \label{fig:setup}
\end{figure}

\subsection{Quantum field dynamics in a SQUID array}
We consider a one-dimensional array of dc-SQUIDs~\cite{Tian2017} as shown in Fig. \ref{fig:setup} (a), each consisting of two identical Josephson junctions with critical current $I_{c0}$. Let $\phi_n$ denote the average of the gauge-invariant phase differences across the two junctions in the $n$th unit cell, which serves as the dynamical phase variable. The Josephson potential of a SQUID depends on the external magnetic flux $\Phi_{\mathrm{ext}}$ as follows:
\begin{align}
U_J(\phi_n)&=E_J(\Phi_{\rm ext})\left(1-\cos\phi_n\right),\\
E_J(\Phi_{\rm ext})
  &=
  2E_{J0}
  \cos\left(
    \frac{\pi\Phi_{\rm ext}}{\Phi_0}
  \right),
  \label{eq:EJ-main}
\end{align}
where $\Phi_0=h/(2e)$ is the magnetic flux quantum, $h$ is Planck's constant, $e$ is the elementary charge, and $E_{J0}=\hbar I_{c0}/(2e)$ with $\hbar=h/(2\pi)$. Thus, each SQUID acts as a flux-tunable Josephson element whose effective Josephson energy can be controlled by the external magnetic flux~\cite{Wilson2011,Lahteenmaki2013,Nation2009,Tian2017,Katayama2023NJP}.

In a one-dimensional SQUID array, neighboring cells are inductively coupled through the inductance $L_0$, giving rise to collective phase dynamics. The Lagrangian is given by
\begin{align}
L=
\sum_n&
\Bigg[
\frac{C}{2}
\left(
\frac{\hbar}{2e}
\right)^2
\dot{\phi}_n^2
-
\frac{1}{2L_0}
\left(
\frac{\hbar}{2e}
\right)^2
\left(
\phi_{n+1}-\phi_n
\right)^2\nonumber
\\
&\hspace{20mm} -
E_J(\Phi_{\mathrm{ext}})
\left(
1-\cos\phi_n
\right)
\Bigg],
\label{eq:discrete-squid-lagrangian}
\end{align}
where $C=2C_J+C_{\rm sh}$ is the effective capacitance
of each SQUID, with $C_J$ being the capacitance of each
Josephson junction and $C_{\rm sh}$ being the shunt capacitance. The three terms in Eq.~\eqref{eq:discrete-squid-lagrangian} represent the capacitive energy, the magnetic energy stored in the inductances, and the flux-controlled Josephson potential, respectively.

In the long-wavelength limit, we take the continuum approximation and expand the Josephson potential to quadratic order in the small-phase regime $|\phi_n|\ll1$. 
We introduce the dimensionless coordinates
$\bar t=\omega_0 t$ and $\bar x=x/\lambda_0$,
where $\omega_0=\sqrt{2eI_{c0}/(\hbar C)}$ and $\lambda_0=a\sqrt{
\hbar/(2e I_{c0} L_0)}$ are the characteristic frequency and length of the array, respectively, with $a$ denoting the lattice spacing.
Introducing the canonically normalized field $\varphi(\bar x,\bar t)=\sqrt{\mathcal K}\,\phi(\bar x,\bar t)$
with $\mathcal K=\hbar/(2e)^2\sqrt{C/L_0}$,
the dimensionless quadratic Lagrangian takes the form
\begin{align}
L^{(2)}=
  \int \mathrm{d}\bar x
  \left[
    \frac12(\partial_{\bar t}\varphi)^2
    -
    \frac12(\partial_{\bar x}\varphi)^2
    -
    \frac12 f(\bar t)\varphi^2
  \right].
  \label{eq:circuit-L-main}
\end{align}
Here, the effective mass-squared term,
\begin{align}
  f(\bar t)
  =
  2\cos\left(
    \frac{\pi\Phi_{\rm ext}(\bar t)}{\Phi_0}
  \right)
  \label{eq:f-flux-main}
\end{align}
can be directly controlled through the external magnetic flux $\Phi_{\rm ext}(\bar t)$. This enables the implementation of a time-dependent effective mass squared.

The scalar field $\varphi$ originates from the quantum degrees of freedom of the superconducting circuit. In each SQUID, the superconducting phase difference and its conjugate charge form a pair of canonical variables. In the continuum limit, the quantized field $\hat\varphi$ and its conjugate momentum $\hat\pi$ satisfy the
equal-time commutation relation
\begin{align} 
[\hat\varphi(\bar x,\bar t),\hat\pi(\bar x',\bar t)]
=
i\delta(\bar x-\bar x').
\end{align}
Thus, controlling $f(\bar t)$ through the external magnetic flux directly modulates the quantum-field Hamiltonian, enabling the simulation of inflationary quantum dynamics.

\subsection{Finite ring and traveling-wave modes}

In cosmology, space is assumed to be infinite, whereas quantum systems realized in the laboratory necessarily have a finite spatial extent.
Establishing a correspondence between these settings is therefore an important issue in analogue cosmology. In our setup, we consider a finite SQUID array forming a ring of circumference $R$ ($\bar R=R/\lambda_0$), as depicted in Fig. \ref{fig:setup} (b), which is decoupled from external transmission lines during the generation of the inflationary quantum state.

Although the ring is formed in a plane, its field dynamics are effectively one-dimensional at frequencies where higher transverse modes are not excited. We therefore introduce a coordinate $0\leq\bar x<\bar R$ along the ring and impose the periodic boundary condition,
\begin{align}
 \hat \varphi(\bar x,\bar t)=\hat\varphi(\bar x+\bar R,\bar t).
  \label{eq:periodic-bc}
\end{align}
A homogeneous ring preserves translational symmetry, while its finite circumference $\bar R$ leads to discrete allowed wavenumbers. We define the positive wavenumbers as
\begin{align}
\bar{k}_l=\frac{2\pi l}{\bar R}>0,
\qquad
(l=1,2,3,\ldots).\label{eq:discrete-wavenumber}
\end{align}
For each $l$, the ring supports two traveling-wave modes with opposite wavenumbers $\bar k_l$ and $-\bar k_l$. The quantum field can thus be expanded as
\begin{align}
\!\!\!\hat{\varphi}(\bar{x},\bar{t})\! = \!\frac{1}{\!\sqrt{\!\bar R}} \sum_{l=1}^\infty\! \left[\hat{a}_{l}u_l(\bar{t})e^{i\bar{k}_l\bar{x}} \!+\! \hat{a}_{-l}u_l(\bar{t})e^{-i\bar{k}_l\bar{x}}\!+\!{\mathrm h.c.}\right]\!,\!
  \label{eq:hat_phi}
\end{align}
where $\hat a_{\pm l}$ are the annihilation operators associated with the ring modes of wavenumbers $\pm\bar k_l$, satisfying
$[\hat a_l,\hat a_{l'}^\dagger]=\delta_{ll'}$. The mode function $u_l(\bar t)$ satisfies
\begin{align}
  \frac{{\rm d}^2 u_l}{{\rm d}\bar t^2}+
  \Big[
    \bar k_l^2+f(\bar t)
  \Big]u_l=0.
  \label{eq:cavity-mode-main}
\end{align}
Comparing Eq.~\eqref{eq:cavity-mode-main} with the Mukhanov--Sasaki equation~\eqref{eq:MS}, we obtain the correspondence
\begin{align}
 \!\! \bar t
  &\longleftrightarrow
  \tau,
  &\!\!
  \bar k_l
  &\longleftrightarrow
  k,
  &
  \!\!u_l
  &\longleftrightarrow
  v_k,
  &\!\!
  f(\bar t)
  &\longleftrightarrow
  -\frac{2+\gamma}{\tau^2}.
  \label{eq:dictionary-main}
\end{align}
From Eq.~\eqref{eq:f-flux-main}, the external magnetic flux required to reproduce the Mukhanov--Sasaki equation~\eqref{eq:MS} is given by
\begin{align}
  \Phi_{\rm ext}(\bar t)
  =
  \frac{\Phi_0}{\pi}
  \arccos\left[
    -\frac{1+\gamma/2}{\bar t^2}
  \right].
  \label{eq:flux-waveform-main}
\end{align}
The resulting mode equation becomes
\begin{align}
  \frac{{\rm d}^2 u_l}{{\rm d}\bar t^2}+
  \left[
    \bar k_l^2
    -
    \frac{2+\gamma}{\bar t^2}
  \right]u_l=0,
  \label{eq:analog-MS-main}
\end{align}
which has the same form as Eq.~\eqref{eq:MS}. Thus, controlling the external magnetic flux allows us to reproduce the quantum dynamics of individual Fourier modes during inflation in the SQUID array.

Our system does not reproduce the expanding (3+1)-dimensional spacetime itself. However, in an isotropic FLRW background~\eqref{eq:FLRW}, the Mukhanov--Sasaki equation~\eqref{eq:MS} depends only on the magnitude of the wavevector, $k=|\bm{k}|$, and not on its direction. The discrete ring modes $\bar k_l$ can therefore sample the wavenumber dependence of the
corresponding three-dimensional theory. Furthermore, the ring modes with opposite wavenumbers $\pm\bar k_l$ provide an analogue of the $(\bm{k},-\bm{k})$ mode pairs in an infinite homogeneous FLRW spacetime. Thus, a one-dimensional ring-shaped superconducting circuit is sufficient to investigate the inflationary quantum dynamics of interest.

In approaches that directly implement an expanding effective spacetime metric, achieving a large amount
of cosmic expansion can be challenging, as it requires either a substantial physical expansion of the system~\cite{Uhlmann2005,Cha2017,Prain2010} or a large variation in the propagation velocity~\cite{Fischer2004,Viermann2022,Sparn2024}. In contrast, our approach directly controls the effective mass squared while keeping both the system size and the characteristic propagation velocity constant. This may allow access to a wider dynamical range of mode evolution, facilitating the study of inflationary quantum dynamics from the early-time oscillatory regime to the late-time
amplification regime.

\subsection{Finite-time protocol}

Analogue cosmology experiments are also subject to finite-time constraints. Unlike the ideal cosmological evolution, which extends from $k\tau\to-\infty$ to $k\tau\to0^-$, the inflationary dynamics in our system must begin and end within a finite time interval. We therefore consider a finite-time protocol consisting of initial vacuum preparation, inflationary evolution, and subsequent free evolution prior to readout.

Specifically, we modulate the effective mass squared as
\begin{align}
f(\bar t)=
\begin{cases}
0
&(\bar t<\bar t_0),\\[0.3em]
-\dfrac{2+\gamma}{\bar t^2}
&(\bar t_0\leq\bar t\leq\bar t_f)\\[0.6em]
0
&(\bar t>\bar t_f)
\end{cases}\,,
\label{eq:protocol-main}
\end{align}
where $\bar t_0<\bar t_f<0$.
Before the modulation begins, each ring mode behaves as a free harmonic oscillator with frequency $\bar k_l$, and its vacuum is prepared as the initial state. By choosing $\bar t_0$ such that $\bar k_l|\bar t_0|\gg1$ for the modes of interest, the inverse-square term is negligible at the onset of modulation, and the initial free vacuum approximates the Bunch--Davies vacuum.

During $\bar t_0\leq\bar t\leq\bar t_f$, each mode
undergoes inflationary evolution governed by
Eq.~\eqref{eq:analog-MS-main}, leading to the amplification
of vacuum fluctuations and the generation of two-mode
squeezed states. At $\bar t=\bar t_f$, the effective
mass-squared term $f(\bar t)$ is returned to zero,
and each mode again behaves as a stable harmonic oscillator.
This allows the quantum state generated during inflationary
evolution to be preserved in the free ring modes
for subsequent readout.

Although Eq.~\eqref{eq:protocol-main} assumes abrupt
switching at the beginning and end of the modulation,
an actual experiment would employ finite-duration ramps.
Furthermore, the SQUID array is subject to the constraint
$|f|\leq2$, as follows from Eq.~\eqref{eq:f-flux-main},
preventing the evolution from reaching the limit
$\bar t\to0^-$. Nevertheless, the late-time regime of
inflationary amplification can be accessed for modes
satisfying $\bar k_l|\bar t_f|\ll1$.

\section{Observing the quantum consistency relation in the analogue universe}
\label{sec:measurement}
In this section, we discuss the quantum states generated
in the ring-shaped SQUID array and their measurement. 
We first show that two-mode squeezing is generated between ring modes with opposite wavenumbers 
and evaluate the power spectrum
and logarithmic negativity from their covariance matrix. We then discuss how the generated quantum states can be
released into external transmission lines and reconstructed
from measured microwave signals.
Finally, we show how these two observables can be used
to test the analogue QCR.

\subsection{Two-mode squeezed state generated in a ring-shaped SQUID array}
As discussed in Sec.~\ref{Two-mode squeezing and quantum entanglement generated during inflation},
the $(\bm{k},-\bm{k})$ mode pairs form two-mode squeezed states in an infinite homogeneous inflationary universe. The same mode-pair structure is reproduced in a finite periodic ring, with the continuous wavevectors
$\pm\bm{k}$ replaced by discrete  wavenumbers $\pm\bar k_l$. 

As described by the protocol in Eq.~\eqref{eq:protocol-main},
the inflationary modulation is terminated at $\bar t_f$,
after which $f(\bar t)=0$ and the modes evolve freely. Introducing the Heisenberg-picture annihilation operators
$\hat c_{\pm l}(\bar t_f)$ associated with these final free modes, the ring field at $\bar t_f$ can be
expanded as
\begin{align}
\hspace{-2mm}
\hat\varphi(\bar x,\bar t_f)
\hspace{-1mm}=\hspace{-1.5mm}
\sum_{l>0}\!
\frac{1}{\!\sqrt{2\bar R\bar k_l}}
\!\left[
e^{i\bar k_l\bar x}
\hat c_l(\bar t_f)
\!+\!
e^{-i\bar k_l\bar x}
\hat c_{-l}(\bar t_f)
\!+\!
\mathrm{h.c.}
\!\right]\!.\hspace{-2mm}
\label{eq:ring-field-t_f}
\end{align}
These operators are related to the initial-vacuum annihilation operators $\hat a_{\pm l}$ through the two-mode Bogoliubov transformation
\begin{align}
  \hat c_l(\bar  t_f)
  &=
  \alpha_l\hat a_l
  +
  \beta_l^*\hat a_{-l}^\dagger,
  \\
  \hat c_{-l}(\bar t_f)
  &=
  \alpha_l\hat a_{-l}
  +
  \beta_l^*\hat a_l^\dagger.
  \label{eq:two-mode-bogo-main}
\end{align}

To determine these coefficients, we consider the mode function $u_l(\bar t)$ during the inflationary
modulation. The general solution of
Eq.~\eqref{eq:analog-MS-main} is expressed in terms of Hankel functions as
\begin{align}
\begin{aligned}
u_l(\bar t)
&=
\frac{\sqrt{-\pi\bar t}}{2}
\left[
A_l H_\nu^{(1)}(\bar z)
+
B_l H_\nu^{(2)}(\bar z)
\right]\\
&\xrightarrow{\bar z_{0}\gg1}
\frac{\sqrt{-\pi\bar t}}{2}
e^{i\pi(2\nu+1)/4}
H_\nu^{(1)}(\bar z),
\label{eq:ring-mode-solution}
\end{aligned}
\end{align}
where $\nu=\sqrt{9/4+\gamma}$, $\bar z=-\bar k_l\bar t$, and $\bar z_0=-\bar k_l\bar t_0$. 
Using the initial free-vacuum conditions at $\bar t_0$,
\begin{align}
u_l(\bar t_0)
=
\frac{e^{-i\bar k_l\bar t_0}}
{\sqrt{2\bar k_l}},
\quad\left.
\frac{\mathrm{d} u_l}{\mathrm{d}\bar t}\right|_{\bar t=\bar t_0}
=
-i\sqrt{\frac{\bar k_l}{2}}\,
e^{-i\bar k_l\bar t_0},
\label{eq:ring-mode-initial}
\end{align}
the coefficients $A_l$ and $B_l$ are given by
\begin{align}
\hspace{-1.5mm}A_l \!&=\!
e^{i\bar z_0}\!\sqrt{\frac{\pi\bar z_0}{8}}
\!\left[\!
H_\nu^{(2)}\!(\bar z_0)
\!+\!i\!\left(\!
H_\nu^{(2)\prime}(\bar z_0)
\!+\!\frac{H_\nu^{(2)}(\bar z_0)}{2\bar z_0}
\!\right)\!
\right]\!,\hspace{-2mm}
\\
\hspace{-1.5mm}B_l &\!=\!
-e^{i\bar z_0}\!\sqrt{\frac{\pi\bar z_0\!}{8}}
\!\left[
H_\nu^{(1)}\!(\bar z_0)
\!+\!i\!\left(
\!H_\nu^{(1)\prime}\!(\bar z_0)
\!+\!\frac{H_\nu^{(1)}(\bar z_0)}{2\bar z_0}
\!\right)\!
\right]\hspace{-1.3mm},\hspace{-1mm}
\end{align}  
where the prime denotes differentiation with respect
to the argument. 
In the limit $\bar z_0\gg1$,
the resulting solution approaches the
Bunch--Davies mode function.

The Bogoliubov coefficients at the end of the modulation are given by
\begin{align} 
\alpha_l &= \sqrt{\frac{\bar k_l}{2}}\,u_l(\bar t_f) + \frac{i}{\sqrt{2\bar k_l}}\,\left.\frac{\mathrm{d}u_l}{\mathrm{d}\bar t}\right|_{\bar t=\bar t_f}, \\ 
\beta_l &= \sqrt{\frac{\bar k_l}{2}}\,u_l(\bar t_f) - \frac{i}{\sqrt{2\bar k_l}}\,\left.\frac{\mathrm{d}u_l}{\mathrm{d}\bar t}\right|_{\bar t=\bar t_f}. 
\end{align}
Since these coefficients satisfy
$|\alpha_l|^2-|\beta_l|^2=1$,
they can be parametrized, up to a phase convention, as
\begin{align} 
\alpha_l &= \cosh r_l, & \beta_l &= e^{-i\theta_l}\sinh r_l, \label{eq:bogo-r-theta} 
\end{align} 
where $r_l$ and $\theta_l$ denote the
two-mode squeezing parameter and squeezing phase
of the $(\bar k_l,-\bar k_l)$ mode pair, respectively. Taking the expectation value in the initial vacuum,
the mean occupation number generated by the modulation is
\begin{align}
  N_l
  =
  \langle \hat c_l^\dagger(\bar t_f)\hat c_l(\bar t_f)\rangle
  =
  |\beta_l|^2
  =
  \sinh^2 r_l.
  \label{eq:Nl-main}
\end{align}

\subsection{Power spectrum and entanglement from the covariance matrix}
Next, to characterize the quantum state generated by the inflationary modulation, we introduce the quadrature operators and the covariance matrix.
The quadrature operators for each ring mode after the modulation ($\bar t\geq\bar t_f$) are defined as
\begin{align}
  \hat X_{\pm l}(\bar t)
  &\hspace{-0.5mm}=\hspace{-0.5mm}
  \frac{
    \hat c_{\pm l}(\bar t)
    +
    \hat c_{\pm l}^\dagger(\bar t)
  }{\sqrt{2}},\,
  \hat P_{\pm l}(\bar t)
 \hspace{-0.5mm} =\hspace{-0.5mm}
  \frac{
    \hat c_{\pm l}(\bar t)
    -
    \hat c_{\pm l}^\dagger(\bar t)
  }{i\sqrt{2}}.\hspace{-0.5mm}
\end{align}
Introducing the quadrature vector
\begin{align}
  \hat{\bm R}_{l}(\bar t)
  &=
  \left(
    \hat X_l(\bar t),
    \hat P_l(\bar t),
    \hat X_{-l}(\bar t),
    \hat P_{-l}(\bar t)
  \right)^T, 
  \label{eq:covariance_vector}
\end{align}
the corresponding covariance matrix is given by
\begin{align}
 \hspace{-1.5mm} (\bm V_{l}(\bar t))_{ij}
  \hspace{-0.5mm}=\hspace{-0.5mm}
  \frac{1}{2}
  \left\langle
    \Delta\hat R_{l,i}(\bar t)\Delta\hat R_{l,j}(\bar t)
\hspace{-0.5mm}+\hspace{-0.5mm}
    \Delta\hat R_{l,j}(\bar t)\Delta\hat R_{l,i}(\bar t)
  \right\rangle,\hspace{-1.5mm}
  \label{eq:ring-covariance}
\end{align}
where $\Delta\hat R_{l,i}\equiv \hat R_{l,i}-\langle\hat R_{l,i}\rangle$ and $i,j=1,\ldots,4$ label the components of the quadrature vector $\hat{\bm R}_l$. The diagonal elements of $\bm V_l$ describe the variances of the individual quadratures, while
the off-diagonal elements characterize the correlations between different quadratures.
Thus, the covariance matrix provides a unified description of the fluctuations and correlations
of the $(\bar k_l,-\bar k_l)$ mode pair.

At the end of the modulation, $\bar t=\bar t_f$, each pair of ring modes $(\bar k_l,-\bar k_l)$ is in an ideal two-mode squeezed state generated from the initial vacuum.
Its covariance matrix takes the form
\begin{align}
  \bm V_{l}(\bar t_f)
  =
  \frac{1}{2}
  \begin{pmatrix}
    \bm A_l & \bm C_l \\
    \bm C_l & \bm A_l
  \end{pmatrix},
  \label{eq:ring-covariance-r-theta}
\end{align}
where
\begin{align}
  \bm A_l
  &=
  \cosh(2r_l)\,\bm I_2,
  \\
  \bm C_l
  &=
  \sinh(2r_l)
  \begin{pmatrix}
    \cos\theta_l & \sin\theta_l \\
    \sin\theta_l & -\cos\theta_l
  \end{pmatrix},
\end{align}
with the $2\times2$ identity matrix $\bm I_2$. From this covariance matrix, both the power spectrum and the entanglement can be evaluated.

\begin{figure}[t]
  \centering

  \begin{overpic}[width=\columnwidth]{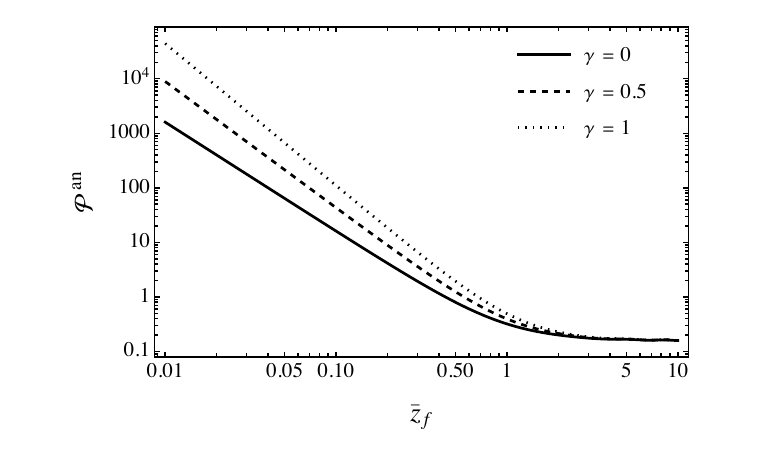}
    \put(3,52){\colorbox{white}{\normalsize\textbf{(a)}}}
  \end{overpic}

  \vspace{1mm}

  \begin{overpic}[width=\columnwidth]{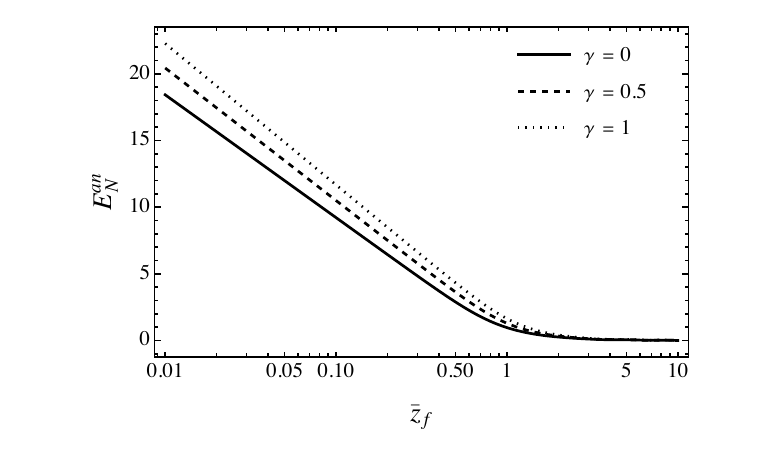}
    \put(3,52){\colorbox{white}{\normalsize\textbf{(b)}}}
  \end{overpic}
  \caption{
   (a) Analogue power spectrum $\mathcal P^{\rm an}$ defined in Eq.~\eqref{eq:Pan-main} and
(b) logarithmic negativity $E_N^{\rm an}$ defined in Eq.~\eqref{eq:EN_an} for different values of $\gamma$.
The evolution starts at $\bar z_0=10$ and proceeds from right to left as $\bar z\equiv-\bar k_l\bar t$ decreases with time.
As the vacuum fluctuations are amplified,
the entanglement also grows, with both growth rates depending on $\gamma$.}
  \label{fig:analog-observables}
\end{figure}

We first consider the power spectrum.
Since our system is one-dimensional, the power spectrum must be defined by taking into account the difference in spatial dimensionality from its three-dimensional cosmological counterpart in Eq.~\eqref{eq:Pv-def}. Defining the $l$th Fourier component as
\begin{align}
\hat\varphi_l(\bar t)
=\frac{1}
{\sqrt{\bar R}}
\int_0^{\bar R} \mathrm{d}\bar x\,
e^{-i\bar k_l\bar x}
\hat\varphi(\bar x,\bar t),
\end{align}
and using Eq.~\eqref{eq:hat_phi}, we obtain the mode spectrum 
at the end of the modulation: \begin{align}
S_\varphi(\bar k_l,\bar t_f)
\equiv
\left\langle
\hat\varphi_l(\bar t_f)
\hat\varphi_l^\dagger(\bar t_f)
\right\rangle=|u_l(\bar t_f)|^2.
\label{eq:ring-spatial-spectrum}
\end{align}
The spatially averaged variance of the field fluctuations over the entire ring can be expressed as
\begin{align}
\begin{aligned}
\frac{1}{\bar R}
\int_0^{\bar R}\mathrm{d}\bar x\,
\left\langle
\hat\varphi^2(\bar x,\bar t_f)
\right\rangle
&=
\frac{2}{\bar R}
\sum_{l>0}
S_\varphi(\bar k_l,\bar t_f)\\
&\longrightarrow
\int_0^\infty \mathrm{d}\ln\bar k\,
\frac{\bar k}{\pi}
S_\varphi(\bar k,\bar t_f),
\end{aligned}
\end{align}
where the continuum limit has been taken in the last line. We therefore define the analogue power spectrum as the contribution to the field variance per logarithmic wavenumber interval in one spatial dimension:
\begin{align}
\mathcal P^{\rm an}(\bar k_l,\bar t_f)
\equiv
\frac{\bar k_l}{\pi}
S_\varphi(\bar k_l,\bar t_f)=\frac{\bar k_l}{\pi}
|u_l(\bar t_f)|^2.
\label{eq:Pan-main}
\end{align}
Although the wavenumber weighting differs from that of the cosmological power spectrum in Eq.~\eqref{eq:Pv-def}, both quantities directly reflect the wavenumber dependence of the mode functions generated by the inflationary evolution.
Figure~\ref{fig:analog-observables}(a) shows the analogue power spectrum for different values of $\gamma$, illustrating how $\gamma$ controls the spectral tilt.

To express the analogue power spectrum in terms of the covariance matrix of the ring modes, we first rewrite the field operator as
\begin{align}
\hspace{-2.5mm}\hat\varphi_l(\bar t_f)
\hspace{-0.8mm}&=\hspace{-0.5mm}
\frac{1}{\sqrt{2\bar k_l}}
\left[
\hat c_l(\bar t_f)
+
\hat c_{-l}^\dagger(\bar t_f)
\right]
\nonumber\\
&=\hspace{-0.6mm}
\frac{1}{2\sqrt{\bar k_l}}
\hspace{-0.5mm}\left[
\hspace{-0.5mm}\hat X_l(\bar t_f)
\hspace{-0.6mm}+\hspace{-0.6mm}
\hat X_{-l}(\bar t_f)
\hspace{-0.6mm}+\hspace{-0.6mm}
i\hspace{-0.5mm}\left(
\hspace{-0.5mm}\hat P_l(\bar t_f)
\hspace{-0.6mm}-\hspace{-0.6mm}
\hat P_{-l}(\bar t_f)\hspace{-0.5mm}
\right)\hspace{-0.6mm}
\right]\hspace{-0.8mm}.\hspace{-2mm}
\end{align}
Since the quadrature expectation values vanish for the state generated from the initial vacuum, the analogue power spectrum can be written as
\begin{align}
\mathcal P^{\rm an}(\bar k_l,\bar t_f)=
\frac{1}{4\pi}
\left[
\operatorname{Tr}\bm V_l+
2(\bm V_l)_{13}
-
2(\bm V_l)_{24}
\right]_{\bar t=\bar t_f}.
\label{eq:ring-power-covariance}
\end{align}
Thus, the analogue power spectrum can be directly evaluated from the covariance matrix of the ring modes.

We next consider the entanglement between the $\bar k_l$ and $-\bar k_l$ modes. The smallest symplectic eigenvalue of the covariance matrix obtained by partial transposition of $\bm V_l(\bar t_f)$~\cite{Peres1996,Simon2000}
is given by
\begin{align}
  \widetilde{\nu}_{-,l}
  =
  \frac{1}{2}e^{-2r_l}.
\end{align}
Introducing the logarithmic negativity as in Sec.~\ref{Two-mode squeezing and quantum entanglement generated during inflation}, we obtain
\begin{align}
\begin{aligned}
E_N^{\rm an}(\bar k_l)
&\equiv
\max\left[
0,
-\ln\left(2\widetilde{\nu}_{-,l}\right)
\right]\,\\
&=
2r_l
=
2\ln\left(
\sqrt{N_l+1}
+
\sqrt{N_l}
\right)\,\\
&\simeq
\ln\left(4N_l\right)\,,
\quad (N_l\gg1). \label{eq:EN_an}
\end{aligned}
\end{align}
This result is identical to that obtained for the corresponding cosmological two-mode squeezed state.
Figure~\ref{fig:analog-observables}(b) shows the logarithmic negativity for different values of $\gamma$, illustrating how $\gamma$ affects its dependence on $\bar z_f$.

Importantly, both the analogue power spectrum and
the entanglement can be extracted from the same
covariance matrix, providing a direct correspondence
with the fluctuations and quantum correlations
of cosmological perturbations.

\begin{figure}[t]
  \centering
  \begin{overpic}[width=\columnwidth]{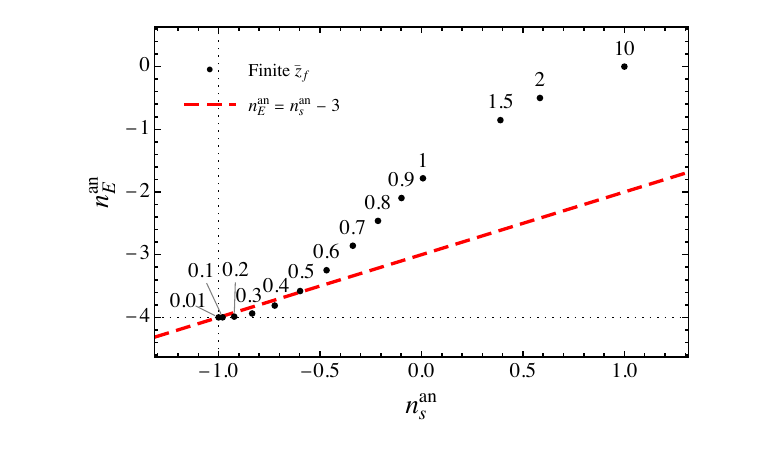}
    \put(3,53){\large\textbf{(a)}}
  \end{overpic}
  \vspace{2mm}
  \begin{overpic}[width=\columnwidth]{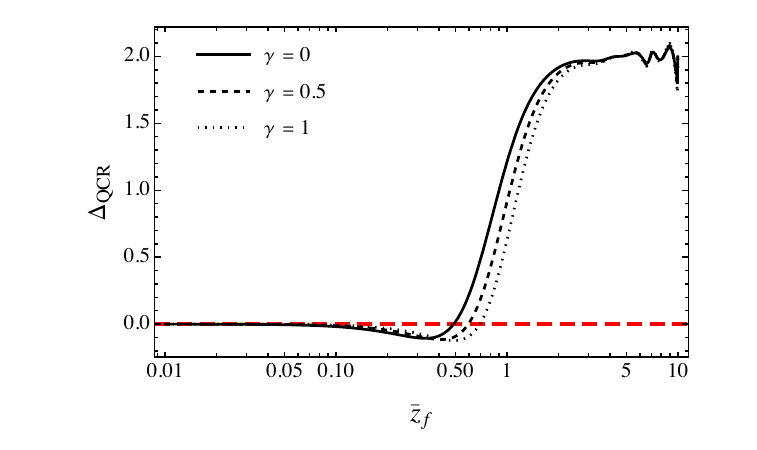}
    \put(3,53){\large\textbf{(b)}}
  \end{overpic}
  \caption{
    (a) Relation between the spectral index $n_s^{\rm an}$ and the entanglement index $n_E^{\rm an}$ at finite $\bar z_f$ for $\gamma=0$ with $\bar z_0=10$. The numbers adjacent to the markers indicate the values of $\bar z_f$, and the red dashed line represents the analogue QCR.     The black dotted lines indicate the asymptotic values $n_s^{\rm an}=-1$ and $n_E^{\rm an}=-4$. (b) Deviation $\Delta_{\rm QCR}$ from the analogue QCR     as a function of $\bar z_f$ with $\bar z_0=10$.
    As time progresses and $\bar z_f$ decreases, both indices approach their asymptotic values, and the QCR becomes a good approximation even before the late-time asymptotic regime is fully reached.    }
  \label{fig:ns-nE}
\end{figure}

\subsection{Readout and quantum state tomography}

\label{subsec:tomography}
We now discuss a scheme for reconstructing the covariance matrix $\bm V_l(\bar t_f)$ of the quantum state generated by the inflationary modulation. 
The proposed two-port readout configuration is shown
in Fig.~\ref{fig:setup}(b), with coupling rates
$\kappa_{\zeta l}$ ($\zeta=1,2$).
To minimize the influence of readout on state generation, we consider tunable couplers that
remain closed during the modulation and are opened only after it ends, releasing the ring modes into external transmission lines.

A local readout port at position $\bar x_\zeta$ couples to a linear combination of the two ring modes labeled by $\pm l$, $e^{i\bar k_l\bar x_\zeta}\hat c_l
+e^{-i\bar k_l\bar x_\zeta}\hat c_{-l}$~\cite{McBroom2024}.
Thus, a single port cannot independently resolve
the two modes.
By employing two ports at different positions,
we can obtain two independent linear combinations,
allowing the reconstruction of both ring modes.

Upon opening the couplers at $\bar t=\bar t_\mathrm{in}$ ($\bar t_\mathrm{in}\geq\bar t_f$), the quantum state stored in the ring is released into the
transmission lines as output pulses.
For each port $\zeta=1,2$, we define a temporal mode
associated with the $l$th ring-mode pair as
\begin{align}
  \hat B_{\zeta l}
  =
  \int \mathrm{d}\bar t\,
  F_{\zeta l}^{*}(\bar t)
  \hat b_\zeta^{\rm out}(\bar t),
  \label{eq:ring-temporal-mode}
\end{align}
where $\hat b_\zeta^{\rm out}(\bar t)$ is the output-field annihilation operator in the transmission line connected to port $\zeta$, and $F_{\zeta l}(\bar t)$ is a  normalized filter function
matched to the mode frequency and release waveform of the ring mode~\cite{Eichler2011-readout}.

Within the input--output formalism, the two output temporal modes are related to the ring modes at the onset of readout $\bar t=\bar t_\mathrm{in}$ by
\begin{align}
  \hat{\bm B}_l
  =
  \bm M_l\hat{\bm c}_l(\bar t_{\rm in})
  +
  \hat{\bm d}_l,
  \label{eq:ring-output-matrix}
\end{align}
with
\begin{align}
  \hat{\bm B}_l
  &=
  \begin{pmatrix}
    \hat B_{1l}\\
    \hat B_{2l}
  \end{pmatrix},
  \quad\hat{\bm c}_l
  =
  \begin{pmatrix}
    \hat c_l\\
    \hat c_{-l}
  \end{pmatrix},\quad
  \hat{\bm d}_l
  =
  \begin{pmatrix}
    \hat d_{1l}\\
    \hat d_{2l}
  \end{pmatrix},
\end{align}
where $\bm M_l$ is the readout transfer matrix and $\hat d_{\zeta l}$ represents added noise associated with the transmission-line inputs and losses during
readout. The detailed input--output description is given in Appendix~\ref{app:readout-derivation}.

When $\det \bm M_l\neq0$, the two ring modes
can be reconstructed using the calibrated
transfer matrix $\bm M_l$.
Phase-coherent IQ measurements with a common local oscillator provide the quadrature statistics of the two output temporal modes~\cite{Menzel2012}.

In the quadrature representation,
Eq.~\eqref{eq:ring-output-matrix} becomes
\begin{align}
  \hat{\bm R}_{B,l}
  =
  \bm T_l\hat{\bm R}_{l}(\bar t_{\rm in})
  +
  \hat{\bm R}_{d,l},\label{eq:ring-quadrature-output}
\end{align}
where $\bm T_l$ is the real $4\times4$ matrix corresponding to $\bm M_l$, and
\begin{align}
  \hat{\bm R}_{B,l}
  &=
  (\hat X_{1l},\hat P_{1l},
   \hat X_{2l},\hat P_{2l})^T,\\
  \hat{\bm R}_{d,l}
  &=
  (\hat X_{d,1l},\hat P_{d,1l},
   \hat X_{d,2l},\hat P_{d,2l})^T,
\end{align}
with the quadrature operators defined as\begin{align}
  \hat X_{\zeta l}
  &=
  \frac{\hat B_{\zeta l}
  +\hat B_{\zeta l}^\dagger}{\sqrt{2}},
  \quad
  \hat P_{\zeta l}
  =
  \frac{\hat B_{\zeta l}
  -\hat B_{\zeta l}^\dagger}{i\sqrt{2}},\\
\hat X_{d,\zeta l}
  &=
  \frac{
    \hat d_{\zeta l}
    +
    \hat d_{\zeta l}^\dagger
  }{\sqrt{2}},
\quad
  \hat P_{d,\zeta l}
  =
  \frac{
    \hat d_{\zeta l}
    -
    \hat d_{\zeta l}^\dagger
  }{i\sqrt{2}}.
\end{align}
Provided that the noise is uncorrelated with the ring modes, the ring covariance matrix can be reconstructed as
\begin{align}
  \bm V_l(\bar t_{\rm in})
  =
  \bm T_l^{-1}
  \left(
    \bm V_{B,l}-\bm V_{d,l}
  \right)
  \left(\bm T_l^{-1}\right)^T,\label{eq:in-matrix}
\end{align}
where $\bm V_{B,l}$ and $\bm V_{d,l}$ denote the measured output and calibrated noise covariance matrices, respectively.
Since the ring modes undergo only known free evolution between $\bar t_f$ and $\bar t_{\rm in}$, the covariance matrix $\bm V_l(\bar t_f)$ can be recovered by reversing the corresponding phase rotations.

By repeating the same modulation and readout protocol
many times, we collect sufficient quadrature statistics
to reconstruct the covariance matrix $\bm V_l(\bar t_f)$. The reconstructed $\bm V_l(\bar t_f)$ 
yields the analogue power spectrum
via Eq.~\eqref{eq:ring-power-covariance} and the logarithmic negativity through partial transposition as defined in Eq.~\eqref{eq:EN_an}, both of which are required to test the QCR.

\subsection{Analogue quantum consistency relation}
As discussed above, the inflationary mode dynamics realized in the ring-shaped SQUID array determine the analogue power spectrum of phase fluctuations, while simultaneously generating two-mode squeezing between the ring modes $\bar k_l$ and $-\bar k_l$.
Consequently, the wavenumber dependences of these two quantities are not independent, as in cosmic inflation.
Here, we formulate an analogue QCR in terms of observables accessible through IQ quadrature measurements.

In cosmology, the spectral index is conventionally evaluated from the wavenumber dependence of the power spectrum at sufficiently late times using Eq.~\eqref{eq:ns-main}. The analogue spectral index can be defined in the same way. 
However, under the Bunch--Davies vacuum initial condition, corresponding to the limit $\bar z_0=-\bar k_l\bar t_0\gg1$, the analogue power spectrum given in Eq.~\eqref{eq:Pan-main} depends on $\bar k$ and $\bar t_f$ only through the combination $\bar z_f=-\bar k\bar t_f$. Therefore, defining the spectral index in terms of $\bar z_f$ is equivalent to the conventional definition based on the wavenumber dependence at fixed time. An important advantage of the analogue system is that the end time $\bar t_f$ of the inflationary modulation can be controlled experimentally unlike cosmological observations, allowing us to probe the dependence on $\bar z_f$ by varying either the wavenumber or the modulation end time.

We therefore define the analogue spectral index as
\begin{align}
\begin{aligned}
  n_s^{\rm an}-1
  &\equiv
  \left.\frac{\mathrm{d}\ln \mathcal P^{\rm an}}
  {\mathrm{d}\ln \bar z_f}\right|_{\bar z_0}
 \\
  &\xrightarrow{\bar z_0\gg1,\;\bar z_f\ll1}
  1-2\nu .
  \label{eq:ns-an-main}
\end{aligned}
\end{align}
Similarly, under the ideal Bunch--Davies vacuum initial condition, the logarithmic negativity $E_N^{\rm an}$ given by Eq.~\eqref{eq:EN_an} is also a function of $\bar z_f$ alone.
We therefore introduce an entanglement spectral index,
\begin{align}
\begin{aligned}
  n_E^{\rm an}(\bar z_f)
  &\equiv
  \left.\frac{
    \mathrm{d}E_N^{\rm an}(\bar z_f)
  }{
    \mathrm{d}\ln\bar z_f
  }\right|_{\bar z_0}\\
  &\xrightarrow{\bar z_{0}\gg1, \bar z_f \ll 1} -(2\nu+1).  \label{eq:nE-an-main}
\end{aligned}
\end{align}
With these definitions, the quantities can be evaluated by varying either $\bar k$ or $\bar t_f$, or by combining both scans, while keeping $\bar z_0$
fixed.

Combining these asymptotic expressions, we obtain the analogue QCR,
\begin{align}
  n_E^\text{an}
  =
  n_s^{\rm an}-3.
  \label{eq:analog-QCR-slope}
\end{align}
The difference in the constant term between the cosmological QCR~\eqref{eq:QCR-slope-main} and the analogue QCR~\eqref{eq:analog-QCR-slope} arises solely from the different definitions of the power spectrum in three and one spatial dimensions. It does not reflect a fundamental difference in the underlying quantum dynamics.

The significance of the analogue QCR lies in establishing a direct, parameter-independent connection between the power spectrum and quantum entanglement generated by the same inflationary mode dynamics. Unlike cosmological observations, the proposed analogue system allows both quantities to be experimentally accessed through the IQ quadrature measurement scheme, enabling a direct test of their predicted relation. This provides an experimental means of exploring
the connection between cosmological observables and
the underlying quantum nature of primordial fluctuations.

In the context of analogue cosmology, the QCR also provides a minimal and direct test of the reproduction of inflationary quantum dynamics. Verifying the QCR requires a consistent realization of the entire process, from the amplification of initial vacuum fluctuations and the formation of the power spectrum to the generation of two-mode entanglement
and quantum-state readout. It therefore serves as an end-to-end test of the
experimental platform. In this sense, we regard the verification of the QCR as an initial benchmark toward a broader experimental program for investigating inflationary quantum dynamics.

\section{Experimental Feasibility}
Here, we evaluate the feasibility of testing the analogue QCR derived in the
preceding section. The QCR is an asymptotic relation that emerges in the late-time regime, $\bar z_f\ll1$. To quantify the deviation from the QCR at finite
$\bar z_f$, we define
\begin{align}
  \Delta_{\rm QCR}
  &\equiv
  n_E^{\rm an}-\left(n_s^{\rm an}-3\right).
  \label{eq:analog-QCR-deviation}
\end{align}
Figure~\ref{fig:ns-nE}(a) shows the relation between
$n_s^{\rm an}$ and $n_E^{\rm an}$ for different
$\bar z_f$ at $\gamma=0$, while
Fig.~\ref{fig:ns-nE}(b) shows $\Delta_{\rm QCR}$ as a function of $\bar z_f$ for different values of $\gamma$. As $\bar z_f$ decreases, both spectral indices approach their asymptotic values, $n_s^{\rm an}=-1$ and $n_E^{\rm an}=-4$ for $\gamma=0$.
The QCR is recovered as $\Delta_{\rm QCR}\to0$ in the $\bar z_f\to 0$ limit.
Therefore, an experimental test of the QCR requires access to sufficiently small $\bar z_f$. In our system, the slopes of $\mathcal P^{\rm an}$ and $E_N^{\rm an}$ can be extracted from measurements at different values of $\bar z_f$.
Since $\bar z_f=\bar k_l|\bar t_f|$, reaching this regime can be achieved by accessing smaller wavenumbers
or extending the inflationary modulation toward
$\bar t=0^-$. However, both are subject to experimental constraints. In the following, we examine the accessible wavenumber range and the limits on the modulation end time. By combining these constraints, we identify the experimentally accessible regime for testing the QCR.

\subsection{Accessible wavenumber range}
The experimentally accessible range of the dimensionless wavenumber is constrained by the finite system size, the validity of the continuum approximation underlying the effective field description, and the initial thermal occupation.

From Eq.~\eqref{eq:discrete-wavenumber},
the finite size of the ring imposes a lower bound,
\begin{align}
\bar k_{\rm array}
=\frac{2\pi}{\bar R}
=\frac{2\pi}{N_{\rm cell}}
\sqrt{\frac{\hbar}{2eI_{c0}L_0}},
\label{eq:k_array}
\end{align}
where $N_{\rm cell}=R/a$ is the total number of SQUID cells. This decreases with increasing $N_{\rm cell}$, $I_{c0}$, or $L_0$ and has no explicit dependence on the cell spacing $a$.

On the other hand, requiring the number of SQUID
cells per wavelength $N_\lambda$ to satisfy
$N_\lambda\geq N_\lambda^{\min}$
gives an upper bound from the continuum approximation,
\begin{align}
\bar k_{\rm cont}
=
\frac{2\pi}{N_\lambda^{\min}}
\frac{\lambda_0}{a}=
\frac{2\pi}{N_\lambda^{\min}}
\sqrt{\frac{\hbar}{2eI_{c0}L_0}},
\end{align}
which increases with decreasing $I_{c0}$ or $L_0$.

To ensure that the initial state is close to the vacuum,
we require the thermal occupation number at the bath
temperature $T_{\rm bath}$,
\begin{align}
n_{\rm th}(\omega_l)
=
\frac{1}{
e^{\hbar\omega_l/(k_{\rm B}T_{\rm bath})}-1
}
\end{align}
not to exceed a prescribed threshold $n_{\rm th}^\mathrm{max}$.
Using the long-wavelength approximation $\bar\omega_l\simeq|\bar k_l|$, this condition gives an additional lower bound,
\begin{align}
\bar k_{\rm th}
=
\bar k_{\rm array}
\left\lceil
\frac{1}{\bar k_{\rm array}}
\frac{k_{\rm B}T_{\rm bath}}{\hbar\omega_0}
\ln\left(1+\frac{1}{n_{\rm th}^\mathrm{max}}\right)
\right\rceil,
\end{align}
where $\lceil\cdot\rceil$ denotes the ceiling function, which accounts for the discrete wavenumbers and ensures $\bar k_{\rm th}\geq\bar k_{\rm array}$ for $T_{\rm bath}>0$. Increasing $\omega_0$ can lower $\bar k_{\rm th}$,
while the discreteness of the wavenumbers introduces
a dependence on $\bar k_{\rm array}$.

Combining these constraints, the experimentally accessible wavenumber range is given by
\begin{align}
\bar k_{\min}
\leq
|\bar k_l|
\leq
\bar k_{\max},
\end{align}
where $\bar k_{\min}=\bar k_{\rm th}$ and $
\bar k_{\max}=
\bar k_{\rm cont}.$

\subsection{Accessible modulation time range}
We now examine the accessible modulation time range, assuming that the external magnetic flux is controlled via a bias line inductively coupled to the SQUID array and driven by an arbitrary waveform generator (AWG).
Writing the absolute value of the modulation end time as $\bar T\equiv|\bar t_f|$, the minimum accessible value $\bar T_{\min}$
is constrained by the available SQUID flux modulation range, the temporal resolution of the AWG, and the validity of
the linearized Josephson potential.

First, the external flux waveform in
Eq.~\eqref{eq:flux-waveform-main}
must be real, which requires
\begin{align}
\bar T\geq
\bar T_{\Phi}
\equiv
\sqrt{1+\frac{\gamma}{2}}.
\end{align}
This constraint arises from the bounded modulation
coefficient $|f|\leq2$ in
Eq.~\eqref{eq:f-flux-main}.

Next, we consider the finite temporal resolution of the AWG characterized by the dimensionless sampling interval
$\Delta\bar t_{\rm AWG}$, which limits the accuracy of the ideal waveform in Eq.~\eqref{eq:flux-waveform-main}, particularly near the end of the modulation where the waveform must be varied rapidly. To estimate the resulting error, we assume that the AWG reproduces
the ideal flux values at discrete times
$\bar t_n$ and
$\bar t_{n+1}=\bar t_n+\Delta\bar t_{\rm AWG}$,
with linear interpolation between adjacent samples:
\begin{align}
\Phi_{\rm AWG}(\bar t)
=
(1-s)\Phi_{\rm ext}(\bar t_n)
+
s\Phi_{\rm ext}(\bar t_{n+1}),
\end{align}
where
$s=(\bar t-\bar t_n)/\Delta\bar t_{\rm AWG}$.
Since the field dynamics are governed by $f(\bar t)$, we evaluate the error in this coefficient rather than in the flux itself. The resulting modulation coefficient is
\begin{align}
f_{\rm AWG}(\bar t)
=
2\cos\left(
\frac{\pi\Phi_{\rm AWG}(\bar t)}{\Phi_0}
\right),
\end{align}
according to Eq.~\eqref{eq:f-flux-main}. 
We focus on the final sampling interval $[-\bar T-\Delta\bar t_{\rm AWG},-\bar T]$, where the rapidly varying flux waveform is
most difficult to approximate. The relative error is defined as the maximum deviation of $f_{\rm AWG}$ from the ideal $f$, normalized by the ideal modulation amplitude
$|f(-\bar T)|$ at the end time:
\begin{align}
\!\epsilon_{\rm AWG}(\bar T)
\!=\!
\frac{\bar T^2}{2+\gamma}
\max_{\bar t\in
[-\bar T-\Delta\bar t_{\rm AWG},-\bar T]}
\left|
f_{\rm AWG}(\bar t)\!-\!f(\bar t)
\right|.\!
\end{align}
The lower bound $\bar T_{\rm AWG}$ is then
determined by a prescribed error tolerance
$\epsilon_{\rm AWG}^{\max}$ through
\begin{align}
\epsilon_{\rm AWG}(\bar T_{\rm AWG})
=
\epsilon_{\rm AWG}^{\max}.\label{eq:T_AWG}
\end{align}
Since $\bar T_{\rm AWG}$ depends on the dimensionless sampling interval $\Delta\bar t_{\rm AWG}
=\omega_0\Delta t_{\rm AWG}$,
decreasing either $\omega_0$ or $\Delta t_{\rm AWG}$ decreases $\bar T_{\rm AWG}$, making the AWG constraint
less restrictive.

Finally, we consider the validity of the linearized Josephson potential.
The nonlinear correction is estimated from the ratio of the quartic to quadratic contributions to the Josephson potential. Assuming a zero-mean Gaussian state and using
the late-time asymptotic form of the mode functions, we obtain
\begin{align}
\epsilon_{\rm nl}
&\!\simeq\!
\frac{\langle\hat \varphi^2\rangle}{4\mathcal K}\!=\!
\frac{2^{2\nu-3}|\Gamma(\nu)|^2}
{\pi\bar R\mathcal K}
\left(\frac{2\pi}{\bar R}\right)^{-2\nu}
\!\!\bar T^{1-2\nu}
\sum_l l^{-2\nu}\!.\!
\end{align}
Requiring
$\epsilon_{\rm nl}\leq\epsilon_{\rm nl}^{\max}$,
we obtain the lower bound
\begin{align}
\bar T_{\rm nl}
=\bar R
\left[
\frac{
2^{2\nu-2}|\Gamma(\nu)|^2
}{
\left(2\pi\right)^{2\nu+1}\mathcal K\,
\epsilon_{\rm nl}^{\max}
}
\sum_l l^{-2\nu}
\right]^{\frac{1}{2\nu-1}},\label{eq:T_nl}
\end{align}
which decreases with decreasing $\bar R$ or increasing $\mathcal K$.
In terms of the circuit parameters, decreasing $N_{\rm cell}$, $I_{c0}$, or $L_0$, or increasing $C$,
makes the nonlinear constraint less restrictive.

Combining these constraints, the minimum
experimentally accessible end-time parameter
is given by
\begin{align}
\bar T_{\min}
=
\max\left(
\bar T_{\Phi},
\bar T_{\rm AWG},
\bar T_{\rm nl}
\right).
\end{align}

In addition, the initial time $\bar t_0$ must be chosen such that the relevant modes satisfy $-\bar k_l\bar t_0\gg1$, allowing the initial vacuum to approximate the Bunch--Davies vacuum. For the smallest accessible wavenumber, this condition requires $|\bar t_0| \gg 1/\bar k_{\min}.$ Thus, accessing smaller wavenumbers requires
the inflationary modulation to begin at an earlier time.
\subsection{Accessible regime}
Combining the constraints on the wavenumber and modulation end time, the minimum experimentally
accessible value of $\bar z_f$ is given by
\begin{align}
\bar z_{\min}
=
\bar k_{\min}\bar T_{\min}.
\end{align}
The constraints discussed above are interrelated through their dependence on the circuit parameters. Therefore, the circuit parameters should be chosen
to reduce $\bar z_{\min}$ while accounting for these competing effects.

\begin{figure}[t]
  \centering
  \includegraphics[width=\columnwidth]
  {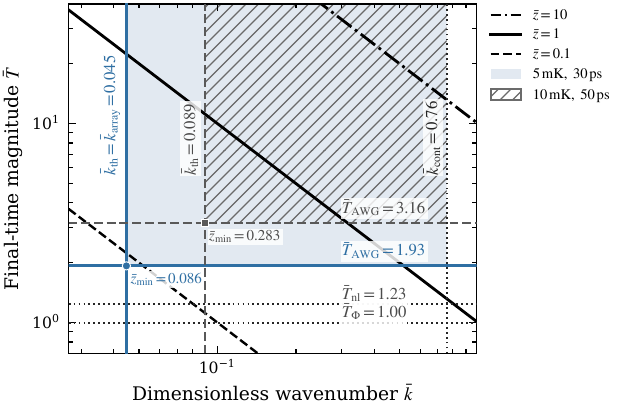}
  \caption{
    Experimentally accessible regime in the
    dimensionless wavenumber $\bar k$ and
    end-time parameter $\bar T$.
    The diagonal lines indicate
    $\bar z=\bar k\bar T=10,1,$ and $0.1$,
    while the vertical and horizontal lines
    represent the constraints on the wavenumber
    and modulation end time, respectively.
    The dashed lines and hatched region correspond
    to $T_{\rm bath}=10\,{\rm mK}$ and
    $\Delta t_{\rm AWG}=50\,{\rm ps}$,
    whereas the solid lines and filled region
    correspond to $T_{\rm bath}=5\,{\rm mK}$ and
    $\Delta t_{\rm AWG}=30\,{\rm ps}$.
  }
  \label{fig:experimental-feasibility}
\end{figure}

To evaluate the accessible regime, we consider the case $\gamma=0$ and representative circuit parameters $I_{c0}=1.5\,\mu{\rm A}$,
$C=3.5\,{\rm pF}$,
$L_0=0.15\,{\rm nH}$,
and $N_\mathrm{cell}=170$,  which yield $\bar R\simeq140.6$,
$\lambda_0/a\simeq1.21$,
$\mathcal K\simeq156.9$,
and $\omega_0\simeq3.61\times10^{10}\,{\rm rad/s}$.
Figure~\ref{fig:experimental-feasibility}
shows the experimentally accessible regime
for these parameters, setting the tolerance parameters to
$N_\lambda^{\min}=10$ and
$n_{\rm th}^\mathrm{max}
=\epsilon_{\rm AWG}^{\max}
=\epsilon_{\rm nl}^{\max}=0.1$.
For these parameters, 
the minimum end-time parameter is primarily
limited by the AWG sampling interval, whereas the lower-wavenumber limit is mainly
determined by the initial thermal occupation
constraint.

For $T_{\rm bath}=10\,{\rm mK}$ and $\Delta t_{\rm AWG}=50\,{\rm ps}$, we obtain $\bar z_{\min}=0.283$, allowing accessible modes to reach the regime $\bar z<1$. Reducing these values to $5\,{\rm mK}$ and $30\,{\rm ps}$ further decreases $\bar z_{\min}$ to $0.086$, enabling access to a deeper late-time regime.
To approximate the Bunch--Davies vacuum, we impose $\bar k_{\min}|\bar t_0|\gtrsim10$, which requires
$|\bar t_0|\gtrsim112$ and $224$ for the lowest accessible modes $l=2$ and $l=1$ under the two experimental conditions, respectively, corresponding to modulation durations
of approximately $3.0$ and $6.1\,{\rm ns}$.
These short modulation durations, enabled by superconducting circuits, are favorable for preserving quantum coherence and facilitate repeated measurements needed to reconstruct covariance matrices.

In addition, it is important to obtain sufficient data points for estimating the slopes of $\mathcal P^{\rm an}$ and $E_N^{\rm an}$. At a fixed modulation end time, the wavenumber spacing is $\Delta\bar k=2\pi/\bar R$, corresponding to $\Delta\bar z_f=2\pi\bar T/\bar R$. For the parameters considered above, 6 and 11 ring-mode pairs can reach $\bar z_f<1$ under the two experimental conditions, respectively. 
Alternatively, by fixing the wavenumber and varying the modulation end time, multiple values of $\bar z_f$ can be sampled even for a single mode pair. Unlike the discrete wavenumbers of the ring, $\bar t_f$ can be varied continuously by adjusting the applied flux waveform, allowing finer sampling of $\bar z_f$. Thus, scanning the modulation end time provides additional data points for evaluating the QCR, even with a limited number of ring modes.

These results suggest that the proposed SQUID ring can access the late-time regime of inflationary dynamics, while providing sufficient flexibility to sample different values of $\bar z_f$. The circuit parameters considered here are not unique, and other parameter sets can yield comparable values of $\bar z_{\min}$. Depending on practical experimental constraints, the circuit parameters can be chosen to prioritize
reducing either $\bar k_{\min}$ or $\bar T_{\min}$. Overall, these results offer a feasible route to experimentally testing the analogue QCR through measurements of both the power spectrum and two-mode entanglement.

\section{Conclusion}
We have proposed a superconducting-circuit analogue of inflation based on a ring-shaped SQUID array to investigate the quantum aspects of inflation that are difficult to probe directly through cosmological observations. By controlling the external magnetic flux, the dynamics of Josephson phase fluctuations in the SQUID array can reproduce the Mukhanov--Sasaki equation governing inflationary fluctuations. We have further shown that the analogue power spectrum and entanglement, both generated by the same underlying squeezing dynamics, satisfy an analogue QCR in the late-time amplification regime.

We have also proposed a measurement scheme to reconstruct the covariance matrix from phase-coherent IQ signals obtained through two readout ports on the ring, from which the analogue power spectrum and logarithmic negativity can be extracted. We have assessed the experimental feasibility and found that values of $\bar z_f$ as small as approximately
$0.1$ can be accessed under representative experimental
conditions. By varying both the wavenumber and the modulation
end time, a sufficient number of data points can be
obtained to evaluate the spectral indices. These results provide a route to experimentally testing the QCR within a single analogue quantum system. Although such an experiment cannot directly establish the quantum origin of cosmological structures, it allows us to investigate the relation between observable fluctuation spectra and the underlying quantum state in inflationary dynamics.

The verification of the QCR would also serve as an initial benchmark toward a broader experimental program for investigating inflationary quantum dynamics.
While we have assumed an initial vacuum state, realistic experiments may involve finite thermal occupation and decoherence induced by coupling to the environment. Investigating their effects on quantum correlations and the robustness of the QCR is an important direction for future work. Furthermore, exploiting the intrinsic nonlinearity of Josephson junctions could extend this approach to interacting inflationary quantum dynamics,
including the generation of non-Gaussian correlations
and the quantum-to-classical transition. In this way, the proposed system offers a platform for experimentally exploring aspects of inflationary quantum dynamics that are difficult to access
directly in the actual Universe.

\begin{acknowledgments}
We thank A. Matsumura, Y. Yamanashi, A. Kusaka, Y. Nakamura, C. W. Sandbo Chang, T. Yamamoto, N. Hatakenaka, M. P. Blencowe, and S. Higashitani for helpful discussions. H.K. was supported by JSPS KAKENHI Grant Numbers JP26H00409 and JP25K17317, as well as by the HIRAKU-Global Program, funded by MEXT's ``Strategic Professional Development Program for Young Researchers.''
T.F. was supported by JSPS KAKENHI Grant Numbers
JP23K03424 and JP26H00407.
\end{acknowledgments}
\appendix

\section{Input--output description of the readout}
\label{app:readout-derivation}

In this Appendix, we present the input--output description~\cite{Gardiner1985,Yurke1984} underlying the readout scheme discussed in Sec.~\ref{subsec:tomography}.
We derive the relation between the ring modes and the output fields, which forms the basis for reconstructing the covariance matrix of the ring modes from the measured output quadratures.

\subsection{Ring--transmission-line coupling}

We consider the dynamics after the inflationary
modulation ends at $\bar t=\bar t_f$, where the field operator is given by Eq.~\eqref{eq:ring-field-t_f}.
To describe the subsequent evolution and readout,
we extend the ring-mode operators
$\hat c_{\pm l}(\bar t_f)$ to arbitrary times
$\bar t\geq\bar t_f$.
The field operator is then expressed as
\begin{align}
\!\!\hat\varphi(\bar x,\bar t)
\!=\!
\sum_{l>0}\!
\frac{1}{\sqrt{2\bar R\bar k_l}}
\!\left[
e^{i\bar k_l\bar x}\hat c_l(\bar t)
\!+\!
e^{-i\bar k_l\bar x}\hat c_{-l}(\bar t)\!+\!
\mathrm{h.c.}\!
\right]\!.\!
\label{eq:ring-field-heisenberg}
\end{align}
Before the readout coupling is switched on at
$\bar t=\bar t_{\rm in}$, the ring modes undergo
free evolution,
\begin{align}
\hat c_{\pm l}(\bar t)
=
e^{-i\bar k_l(\bar t-\bar t_f)}
\hat c_{\pm l}(\bar t_f).
\end{align}

A local readout port at position $\bar x_\zeta$ couples to the ring field at that position.
The contribution from the $(\bar k_l,-\bar k_l)$ mode pair
is given by
\begin{align}
\hspace{-1mm} \hat\varphi^{(l)}\!(\bar x_\zeta,\bar t)
\hspace{-1mm}=\hspace{-1mm}
  \frac{1}{\!\sqrt{2\bar R\bar k_l}}
  \!\left[
    e^{i\bar k_l\bar x_\zeta}\hat c_l(\bar t)
    \!+\!
    e^{-i\bar k_l\bar x_\zeta}\hat c_{-l}(\bar t)
    \!+\!
    \mathrm{h.c.}
  \right]\!.\hspace{-2mm}
\end{align}
Thus, each local port couples to a linear
combination of the two ring modes.

The electromagnetic field in the transmission line connected to port $\zeta$
is described by a continuum of bosonic modes
$\hat b_{\zeta,\bar \omega}$ satisfying
\begin{align}
  \left[
    \hat b_{\zeta,\bar \omega},
    \hat b_{\zeta',\bar \omega'}^\dagger
  \right]
  =
  \delta_{\zeta\zeta'}
  \delta(\bar \omega-\bar \omega').
\end{align}
Assuming weak coupling,
$\bar\kappa_{\zeta l}(\bar t)\ll\bar k_l$,
and sufficiently slow switching of the couplers,
the dimensionless interaction Hamiltonian
for the $(\bar k_l,-\bar k_l)$ mode pair can be written
within the rotating-wave approximation as
\begin{align}
  \hat H_{{\rm int},l}
  =&
  i
  \sum_{\zeta}
  \int \mathrm{d}\bar\omega\,
  \sqrt{\frac{\bar\kappa_{\zeta l}(\bar t)}{2\pi}}
  \notag\\
  &\times
  \biggl[
    \hat b_{\zeta,\bar\omega}^\dagger
    \left(
      e^{i\bar k_l\bar x_\zeta}\hat c_l
      +
      e^{-i\bar k_l\bar x_\zeta}\hat c_{-l}
    \right)
    -
    \mathrm{h.c.}
  \biggr],
  \label{eq:ring-readout-Hint}
\end{align}
with the dimensionless coupling rate
$\bar\kappa_{\zeta l}(\bar t)
=\kappa_{\zeta l}(t)/\omega_0$.

The dimensionless free Hamiltonians of the ring modes and transmission-line modes are given by
\begin{align}
  \hat H_{{\rm ring},l}
  &=
  \bar k_l
  \left(
    \hat c_l^\dagger\hat c_l
    +
    \hat c_{-l}^\dagger\hat c_{-l}
  \right),\\
  \hat H_{\rm TL}
  &=
  \sum_\zeta
  \int \mathrm{d}\bar\omega\,
  \bar\omega\,
  \hat b_{\zeta,\bar\omega}^\dagger
  \hat b_{\zeta,\bar\omega}.
\end{align}
Together with the interaction Hamiltonian
in Eq.~\eqref{eq:ring-readout-Hint},
the Heisenberg equations for the ring modes become
\begin{align}
  \frac{\mathrm{d}\hat c_l}{\mathrm{d}\bar t}
  &=
  -i\bar k_l\hat c_l
  -
  \sum_\zeta
  e^{-i\bar k_l\bar x_\zeta}
  \sqrt{\frac{\bar\kappa_{\zeta l}(\bar t)}{2\pi}}
  \int \mathrm{d}\bar\omega\,
  \hat b_{\zeta,\bar\omega},\label{eq:ring-Heisenberg-c1}\\
  \frac{\mathrm{d}\hat c_{-l}}{\mathrm{d}\bar t}
  &=
  -i\bar k_l\hat c_{-l}
  -
  \sum_\zeta
  e^{i\bar k_l\bar x_\zeta}
  \sqrt{\frac{\bar\kappa_{\zeta l}(\bar t)}{2\pi}}
  \int \mathrm{d}\bar\omega\,
  \hat b_{\zeta,\bar\omega}.
  \label{eq:ring-Heisenberg-c2}
\end{align}
The transmission-line modes obey
\begin{align}
  \frac{\mathrm{d}\hat b_{\zeta,\bar\omega}}{\mathrm{d}\bar t}
  \!=\!
  -i\bar\omega\hat b_{\zeta,\bar\omega}\!+\!\sqrt{\frac{\bar\kappa_{\zeta l}(\bar t)}{2\pi}}
  \left(\!
    e^{i\bar k_l\bar x_\zeta}\hat c_l \!+\!
    e^{-i\bar k_l\bar x_\zeta}\hat c_{-l}\!
  \right)\!.\!
  \label{eq:ring-Heisenberg-b}
\end{align}
These coupled equations provide the starting point
for deriving the input--output relations in the
following subsection.

\subsection{Input--output relations}

Formally integrating Eq.~\eqref{eq:ring-Heisenberg-b},
we define the input and output fields as
\begin{align}
\hspace{-0.5mm}  \hat b_\zeta^{\rm in/out}(\bar t)
  \equiv
  \frac{1}{\sqrt{2\pi}}
  \int \mathrm{d}\bar\omega\,
  e^{-i\bar\omega(\bar t-\bar t_{\rm in/out})}
  \hat b_{\zeta,\bar\omega}(\bar t_{\rm in/out}),\hspace{-0.5mm}
  \label{eq:input-output-field}
\end{align}
where $\bar t_{\rm in}$ and $\bar t_{\rm out}$
denote the beginning and end of the readout
interval, respectively.

Under the Markov approximation,
the input and output fields satisfy
\begin{align}
  \hat{\bm b}^{\rm out}(\bar t)
  =
  \hat{\bm b}^{\rm in}(\bar t)
  +
  \bm K_l(\bar t)\hat{\bm c}_l(\bar t),
  \label{eq:ring-input-output-port}
\end{align}
where
\begin{align}
  \hat{\bm b}^{\rm in/out}
  =
  \begin{pmatrix}
    \hat b_1^{\rm in/out}\\
    \hat b_2^{\rm in/out}
  \end{pmatrix}.
\end{align}
The time-dependent coupling matrix
$\bm K_l(\bar t)$ is given by
\begin{align}
  \bm K_l(\bar t)
  =
  \begin{pmatrix}
    \sqrt{\bar\kappa_{1l}(\bar t)}\,
    e^{i\bar k_l\bar x_1}
    &
    \sqrt{\bar\kappa_{1l}(\bar t)}\,
    e^{-i\bar k_l\bar x_1}
    \\
    \sqrt{\bar\kappa_{2l}(\bar t)}\,
    e^{i\bar k_l\bar x_2}
    &
    \sqrt{\bar\kappa_{2l}(\bar t)}\,
    e^{-i\bar k_l\bar x_2}
  \end{pmatrix}.
  \label{eq:ring-coupling-matrix}
\end{align}

Substituting the formal solution of Eq.~\eqref{eq:ring-Heisenberg-b} into Eqs.~\eqref{eq:ring-Heisenberg-c1} and ~\eqref{eq:ring-Heisenberg-c2} and applying the Markov approximation, we obtain the two-mode quantum Langevin equation
\begin{align}
  \frac{\mathrm{d}\hat{\bm c}_l}{\mathrm{d}\bar t}
  =
  -i\bar k_l\hat{\bm c}_l
  -
  \frac{1}{2}
  \bm K_l^\dagger(\bar t)\bm K_l(\bar t)
  \hat{\bm c}_l
  -
  \bm K_l^\dagger(\bar t)
  \hat{\bm b}^{\rm in}(\bar t),
  \label{eq:two-mode-Langevin}
\end{align}
where
\begin{align}
  &\bm K_l^\dagger(\bar t)\bm K_l(\bar t)
  \notag\\
  &=
  \begin{pmatrix}
    \displaystyle\sum_\zeta\bar\kappa_{\zeta l}(\bar t)
    &
    \displaystyle\sum_\zeta
    \bar\kappa_{\zeta l}(\bar t)
    e^{-2i\bar k_l\bar x_\zeta}
    \\
    \displaystyle\sum_\zeta
    \bar\kappa_{\zeta l}(\bar t)
    e^{2i\bar k_l\bar x_\zeta}
    &
    \displaystyle\sum_\zeta\bar\kappa_{\zeta l}(\bar t)
  \end{pmatrix}.
  \label{eq:ring-damping-matrix}
\end{align}
The diagonal elements describe damping due to the emission of the ring modes into the transmission lines, whereas the off-diagonal elements describe readout-induced mode mixing arising from the coupling of each port to both the $\bar k_l$ and $-\bar k_l$ modes.

\subsection{Temporal-mode reconstruction}

We now derive the relation between the initial ring modes and the output temporal modes defined in Eq.~\eqref{eq:ring-temporal-mode}. 

The formal solution of the quantum Langevin equation, Eq.~\eqref{eq:two-mode-Langevin}, is given by
\begin{align}
\hspace{-1.3mm}\hat{\bm c}_l(\bar t)
  \hspace{-1mm}=\hspace{-0.5mm}
  \bm U_l(\bar t,\bar t_{\rm in})
  \hat{\bm c}_l(\bar t_{\rm in})
 \hspace{-0.5mm} -\hspace{-1.5mm}
  \int_{\bar t_{\rm in}}^{\bar t}\!\!\!
  \mathrm{d}\bar t'
  \bm U_l(\bar t,\bar t')
  \bm K_l^\dagger(\bar t')
  \hat{\bm b}^{\rm in}(\bar t'),\hspace{-1mm}
\end{align}
where $\bm U_l(\bar t,\bar t')$ is the propagator
satisfying
\begin{align}
  \frac{\partial}{\partial\bar t}
  \bm U_l(\bar t,\bar t')
  &=
  \left[
    -i\bar k_l\bm I_2
    -
    \frac12
    \bm K_l^\dagger(\bar t)\bm K_l(\bar t)
  \right]
  \bm U_l(\bar t,\bar t'),
\end{align}
with $\bm U_l(\bar t',\bar t')=\bm I_2$.

Substituting this solution into
Eq.~\eqref{eq:ring-input-output-port}
and applying the temporal filtering defined
in Eq.~\eqref{eq:ring-temporal-mode},
we obtain Eq.~\eqref{eq:ring-output-matrix},
with the transfer matrix
\begin{align}
  (\bm M_l)_{\zeta\sigma}
  =
  \int_{\bar t_{\rm in}}^{\bar t_{\rm out}}
  \mathrm{d}\bar t\,
  F_{\zeta l}^*(\bar t)
  \left[
    \bm K_l(\bar t)
    \bm U_l(\bar t,\bar t_{\rm in})
  \right]_{\zeta\sigma},
  \label{eq:appendix-transfer-matrix}
\end{align}
where $\sigma=1,2$ labels the $\bar k_l$ and $-\bar k_l$ ring modes, respectively.

Expressing Eq.~\eqref{eq:ring-output-matrix}
in terms of quadratures, the complex transfer
matrix $\bm M_l$ is represented by a real
$4\times4$ matrix $\bm T_l$, whose $2\times2$
blocks are given by
\begin{align}
  (\bm T_l)_{\zeta\sigma}
  =
  \begin{pmatrix}
    \mathrm{Re}(\bm M_l)_{\zeta\sigma}
    &
    -\mathrm{Im}(\bm M_l)_{\zeta\sigma}
    \\
    \mathrm{Im}(\bm M_l)_{\zeta\sigma}
    &
    \mathrm{Re}(\bm M_l)_{\zeta\sigma}
  \end{pmatrix}.
  \label{eq:appendix-quadrature-transfer}
\end{align}
This yields the quadrature relation given in
Eq.~\eqref{eq:ring-quadrature-output}. 

The readout scheme reconstructs the covariance matrix
at $\bar t_{\rm in}$ as represented in Eq.~\eqref{eq:in-matrix}, whereas our quantity of interest
is the covariance matrix at the end of the
inflationary modulation, $\bar t_f$.
Since the ring modes undergo free evolution
between these two times, the corresponding
covariance matrices are related by
\begin{align}
  \bm V_l(\bar t_{\rm in})
  =
  \bm G_l\bm V_l(\bar t_f)\bm G_l^T,
\end{align}
where
\begin{align}
\!\bm G_l
  \!&=\!
  \!\begin{pmatrix}
    \bm R(\chi_l)&0\\
    0&\bm R(\chi_l)
  \end{pmatrix}\!,\!\!
  \!\!\quad
  \bm R(\chi_l)
  \!=\!
 \! \begin{pmatrix}
    \cos\chi_l&\sin\chi_l\\
    -\!\sin\chi_l&\cos\chi_l
  \end{pmatrix}\!,\!
\end{align}
with
$\chi_l=\bar k_l(\bar t_{\rm in}-\bar t_f)$.
Thus, the covariance matrix $\bm V_l(\bar t_f)$
can be reconstructed by combining the readout transfer matrix with the inverse of these known phase rotations.

To apply this reconstruction procedure to a specific experimental setup, the coupling profiles
$\bar\kappa_{\zeta l}(\bar t)$,
port positions $\bar x_\zeta$,
readout interval $[\bar t_{\rm in},\bar t_{\rm out}]$, and temporal filters $F_{\zeta l}(\bar t)$ should be specified.
The coupling profiles and port positions
determine the propagator $\bm U_l$,
while the readout interval and temporal filters then determine the transfer matrix $\bm M_l$. The ring covariance matrix can thus be reconstructed from the measured output signals after noise calibration.

\bibliography{ref_Analogue-Inflation}

\end{document}